\documentclass[twocolumn]{aastex631}
\usepackage[utf8]{inputenc}
\usepackage[english]{babel}
\usepackage{amsmath} 
\usepackage{xspace}
\usepackage{cutwin}

\newcommand*{\muCep}{$\mu$~Cep\xspace}%
\newcommand*{\corundum}{Al$_2$O$_3$\xspace}%

\newcommand{\zenodo}{\href{https://doi.org/10.5281/zenodo.24715355}{10.5281/zenodo.24715355}}

\newcommand{\Vskycloud}{$32.8\pm0.9~\mathrm{km\cdot s^{-1}}$}
\newcommand{\cloudtzero}{1998.8\pm0.5}
\newcommand{\cloudtime}{29\xspace}
\newcommand{\Vskyinner}{$6.0\pm1.1~\mathrm{km\cdot s^{-1}}$\xspace}
\newcommand{\tintrv}{8.7\xspace}
\newcommand{\nepochs}{43\xspace}

\newcommand{\Mdustinner}{$(1.36\pm0.15)\times10^{-8}M_\odot$\xspace}
\newcommand{\Mgasinner}{$(1.13\pm0.13)\times10^{-4}M_\odot$\xspace}
\newcommand{\Mdustside}{$(4.5\pm0.4)\times10^{-8}M_\odot$\xspace}
\newcommand{\Mgasside}{$(1.28\pm0.15)\times10^{-5}M_\odot$\xspace}
\newcommand{\Mdustshell}{$(8.4\pm0.6)\times10^{-4}M_\odot$\xspace}
\newcommand{\Mgasshell}{$0.23\pm0.02 M_\odot$\xspace}

\newcommand{\rinner}{$1-3R_\star$\xspace}
\newcommand{\router}{$6-22R_\star$\xspace}

\begin{document}

\title{Wind acceleration zone of \muCep resolved by differential speckle polarimetry}

\correspondingauthor{Boris S. Safonov}
\email{safonov@sai.msu.ru}

\author[0000-0003-1713-3208]{Boris S. Safonov}
\affiliation{Sternberg Astronomical Institute Lomonosov Moscow State University \\
Universitetskii prospekt, 13, Moscow, Russian Federation, 119992}

\author{Anastasia E. Fedotova}
\affiliation{Department of Physics Lomonosov Moscow State University \\
Moscow, Russian Federation, 119992}

\author[0000-0002-7910-6662]{Maria S. Murga}
\affiliation{Institute of Astronomy of Russian Academy of Science \\
Pyatnitskaya, 48, Moscow, Russian Federation, 119017}

\author[0000-0003-0647-6133]{Ivan A. Strakhov}
\affiliation{Sternberg Astronomical Institute Lomonosov Moscow State University \\
Universitetskii prospekt, 13, Moscow, Russian Federation, 119992}

\author[0009-0004-2210-2718]{Dmitrii A. Kriuchkovskii}
\affiliation{Sternberg Astronomical Institute Lomonosov Moscow State University \\
Universitetskii prospekt, 13, Moscow, Russian Federation, 119992}

\author[0000-0003-2228-7914]{Maria V. Goliguzova}
\affiliation{Sternberg Astronomical Institute Lomonosov Moscow State University \\
Universitetskii prospekt, 13, Moscow, Russian Federation, 119992}

\begin{abstract}
The winds of red supergiants shape the interstellar medium, enrich it chemically, and strongly affect stellar evolution. The role of dust in the RSG wind acceleration mechanism remains uncertain. In this work, we investigate the wind driving mechanism of the RSG \muCep using resolved, multi--epoch Differential Speckle Polarimetry (DSP) observations at wavelengths of 550, 625, and 880~nm. These data reveal a dusty reflection nebula composed of two distinct structures: an inner envelope surrounding the star from 1 to 3$R_\star$ from the photosphere, and a side cloud stretching from 6 to 22$R_\star$ at a position angle of $200^{\circ}$. The spectral energy distribution (SED) from the literature indicates the existence of an additional outer dust shell. By modeling of DSP and SED observations with Monte Carlo radiative transfer, we derive the masses of dusty components: \Mdustinner, \Mdustside, and \Mdustshell for the inner envelope, side cloud, and outer shell, respectively. The $\tintrv$~yr baseline of our observations allows us to reliably measure the projection of velocity of side cloud in the sky plane: \Vskycloud. The cloud generation started at $\cloudtzero$ yr and continued for \cloudtime yr. At the same time, the innermost envelope remained stationary. A radiative pressure analysis shows that dust cannot drive the wind in the inner envelope, whereas it can in the side cloud. Nonetheless, the bulk of the gas mass loss is not associated with the side cloud and is not dust-driven.
\end{abstract}


\section{Introduction} \label{sec:intro}

The Red Supergiant (RSG) phase is a final stage in the evolution of a massive star. RSG stars exhibit intense mass loss in the form of a dust--laden stellar wind. The exact contribution of radiation pressure on dust particles to wind driving remains a topic of active research. In the model by \citet{Gail2020}, silicate dust accelerates the dust--gas mixture as soon as the gas temperature decreases enough for such dust to become stable, at distances of $7-10 R_\star$ from the photosphere. At closer distances to the star, there is a reservoir of Al$_2$O$_3$ dust, which does not experience enough light pressure to drive the wind. At the same time, the model by \citet{Kee2021} does not require dust at all, claiming that turbulent pressure provides the pure gas with enough momentum to leave the star.

High angular resolution observations provide evidence for the existence of dust around the RSGs $\alpha$~Ori \citep{Kervella2016b,Haubois2023,Safonov2020} and $\alpha$~Sco \citep{Cannon2021} at distances of $2-3R_\star$ from the photosphere. These inner envelopes appear very compact, and their density drops much faster than the $\rho\sim r^{-2}$ law, indicating that they are not part of an outflow at constant velocity with constant mass loss.

\begin{deluxetable}{ccccccc}[t!]
\caption{Summary of the known parameters of \muCep.
\label{tab:stellar_parameters}}
\tablewidth{0pt}
\tablehead{\colhead{Parameter} & \colhead{Value} & \colhead{Reference} \\}
\startdata
RA (J2000)    & 21:43:30.46 & 1 \\
Dec (J2000)   & +58:46:48.17 & 1 \\
Distance      & 870 pc & 2 \\
$T_\mathrm{eff}$ & 3750 K & 2 \\
$\log g$         & 0      & 2 \\
$A_V$             & 2.01       & 3 \\
$L$              & $3.4\times10^5\,\,L_\odot$       & 3 \\
$R_\star$        & $8.95$~AU      & 6 \\ 
$M$              & $15 M_\odot$       & 4 \\
$\dot M$         & $4\times10^{-6}\,\,M_\odot$yr$^{-1}$ & 2 \\
$v_\mathrm{exp}$ & 35 km s$^{-1}$ & 5 \\
\enddata
\tablecomments{References: (1) \citep{Gaia2018}, (2) \citep{Shenoy2016}, (3) \citep{Levesque2005}, (4) \citep{Gail2020}, (5) \citep{De_Beck2010}, (6) \citep{Mozurkewich2003}}
\end{deluxetable}

\muCep (HD 206936) is one of nearby RSGs whose mass loss has been extensively investigated on different spatial scales. The parameters of \muCep and its envelope known from the literature are summarized in Table~\ref{tab:stellar_parameters}. The distance to the object is uncertain; here we adopt a distance of 870~pc for ease of comparison with \citep{Shenoy2016,Gail2020}. 

The thermal emission of dust around \muCep, both resolved and unresolved, was reported by \citet{Schuster2007,deWit2008,Cox2012,Shenoy2016,Montarges2019}. \citet{Shenoy2016} modeled the SED covering the wavelength range from 0.4 to 160~$\mu$m and images in the far-infrared (far-IR; 11--37~$\mu$m) with a centrally symmetric dust outflow filling the space extending from 96~AU to 96000~AU from the star. They estimated the average mass loss in the form of gas to be $4\times10^{-6} M_\odot$yr$^{-1}$ assuming a gas--to--dust mass ratio of 100. 

Recent NOEMA observations of the CO emission by \citet{Montarges2019} revealed a highly inhomogeneous and clumpy gaseous circumstellar environment, including a prominent CO clump located at a projected distance of $\approx1150$~AU from the star. They suggest that the mass loss from $\mu$ Cep is not spatially smooth and may involve episodic or clumpy outflow components.

\citet{Schuster2006} searched for scattered radiation from circumstellar dust around \muCep with HST, with negative results. Previously, we presented observations of \muCep at $\lambda=880$~nm with the SPeckle Polarimeter conducted as part of a methodological study \citep{Safonov2019}. The data obtained at the end of 2017 indicated the presence of a compact nebulosity in polarized light located at $0.12^{\prime\prime}$, which corresponds to 105~AU at the distance of the object. 

\begin{figure}[t]
  \center
  \includegraphics[width=1.0\linewidth]{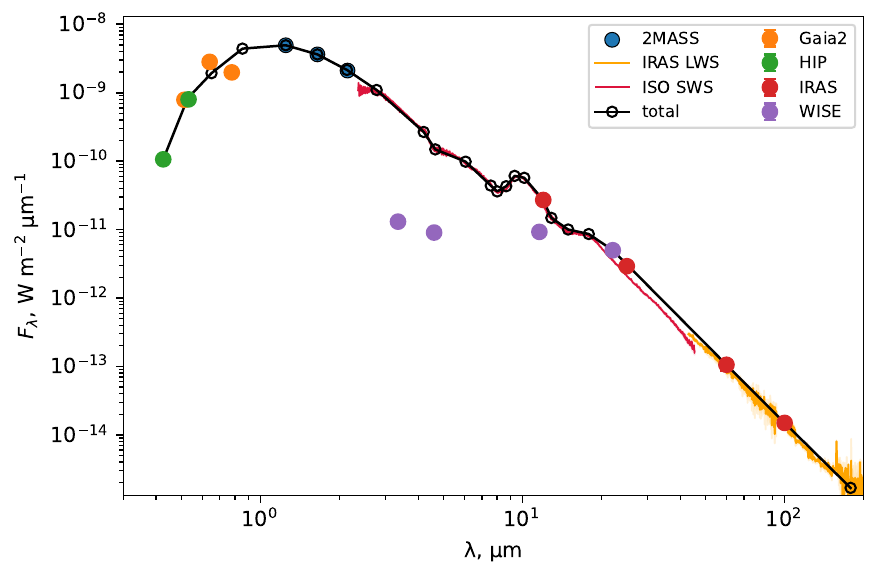}
  \caption{The SED of \muCep. Colored lines and symbols indicate photometry and spectroscopy from different sources. The black line with empty circles indicates the total observed SED.}
  \label{fig:SEDobs}
\end{figure}

Here we analyze observations of the circumstellar dusty envelope around \muCep obtained at $\lambda=550, 625, 880$~nm with the SPeckle Polarimeter using the method of Differential Speckle Polarimetry (DSP). In total, \nepochs epochs spanning \tintrv~yr were collected (Sec.~\ref{sec:obs}). We interpret these observations with a simple geometric model to study the temporal variability of the envelope morphology (Sec.~\ref{sec:geometric}). We model our high-angular-resolution data along with the SED of thermal radiation from the dust using Monte Carlo radiation transfer (MCRT) to infer the parameters of the dust envelope and the microscopic properties of dust particles (Sec.~\ref{sec:mcrt}). We then estimate the ratio of radiative pressure on dust to the gravitational pull experienced by the gas--dust mixture, the Eddington factor $\Gamma$ (Sec.~\ref{sec:radpressure}). The paper ends with a discussion (Sec.~\ref{sec:discussion}) and concluding remarks (Sec.~\ref{sec:conclusion}).


\begin{figure*}[ht]
  \center
\begin{flushleft}
  \includegraphics[width=1.0\linewidth]{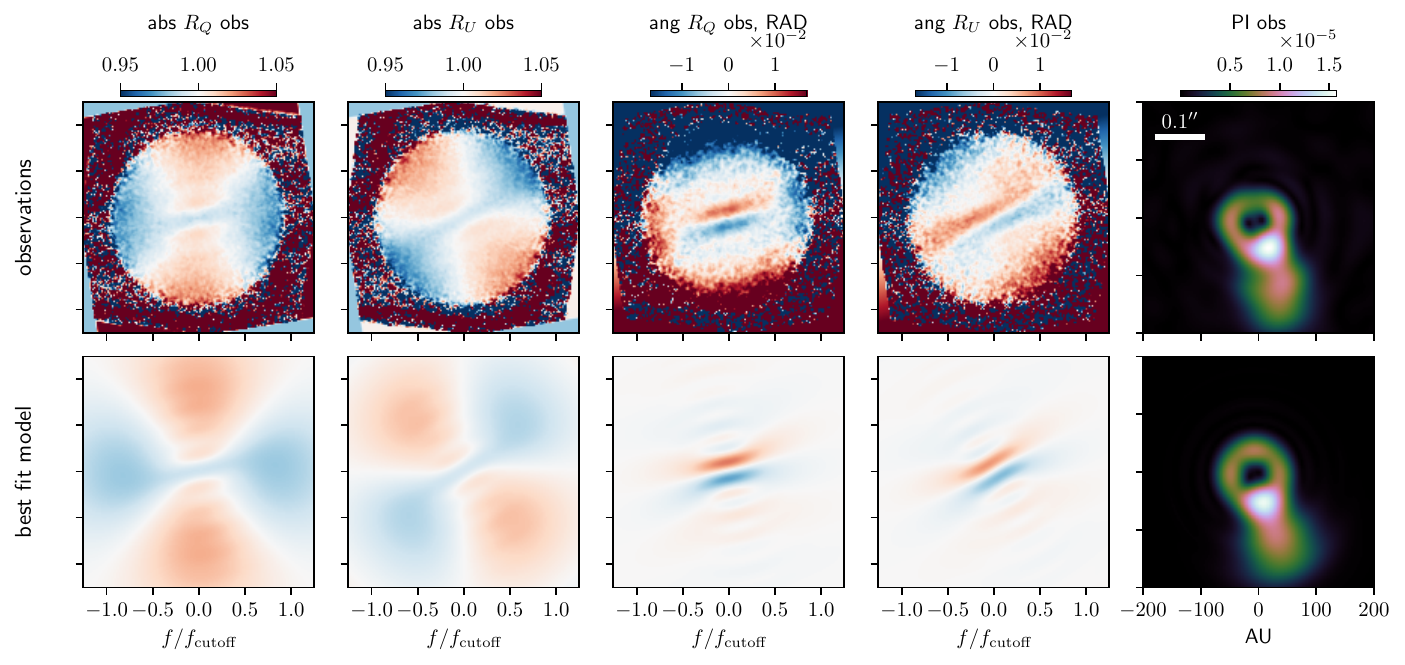}\\[-26pt]
  \includegraphics[width=0.8\linewidth]{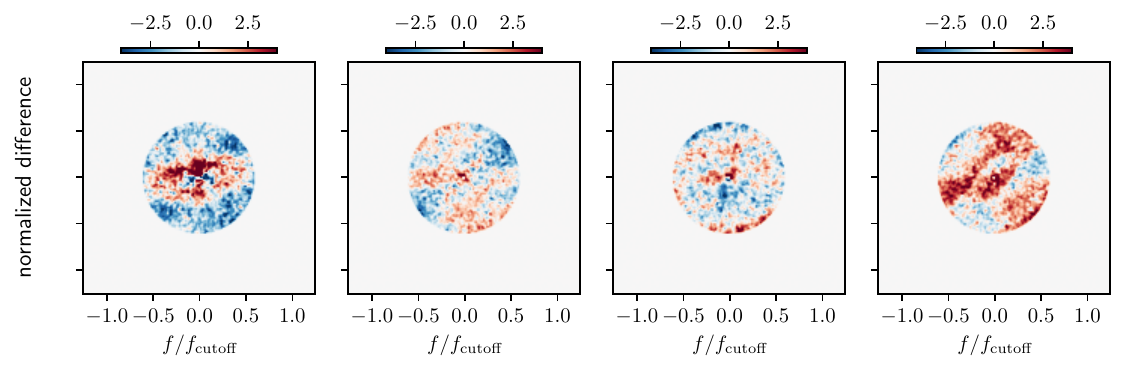}
\end{flushleft}  
  \caption{DSP observation obtained on January 7, 2026, in the 625~nm band and its fitting with the geometric model. Rows from top to bottom: observations, model, difference normalized by error of observations. Columns: DPV components $|\mathcal{R}_Q|$, $|\mathcal{R}_U|$, $\mathrm{arg}\mathcal{R}_Q$, $\mathrm{arg}\mathcal{R}_U$, image in polarized intensity $I_p$, reconstructed from DPV reduced for total polarization and total polaroastrometric signal. The units of $I_p$ are the polarized flux relative to total unpolarized flux of the star. In all panels, North is up, East is to the left. The observational data for this plot and the data for all considered epochs and bands are available at \zenodo.}
  \label{fig:geometric_oneepoch}
\end{figure*}

\section{OBSERVATIONS}
\label{sec:obs}

\subsection{Spectral Energy Distribution}
\label{subs:SED}

We used the SED constructed from several sources of photometry and spectroscopy by \citet{Tatarnikov2024}. For the optical data TYCHO-2 \citep{Hog2000} and Gaia \citep{Gaia2018} were used. For the infrared data, 2MASS \citep{Cutri2003}, IRAS \citep{IRAS1988}, ISO \citep{isohpdp}, and WISE \citep{Cutri2012} were used. The SED was corrected for interstellar extinction assuming $A_V=2.01$ \citep{Levesque2005}, according to the reddening law by \citet{Cardelli1988}. The resulting SED is presented in Fig.~\ref{fig:SEDobs}.

\subsection{Differential Speckle Polarimetry}
\label{subs:DPVobs}

We observed \muCep using the SPeckle Polarimeter \citep{Safonov2017} over multiple epochs spanning the period from December 2, 2017, to April 29, 2026. The instrument was mounted on the 2.5-m telescope of the Caucasian Mountain Observatory of the Sternberg Astronomical Institute of Lomonosov Moscow State University. All of the observations (\nepochs epochs) were conducted at three bands centered at 550, 625, and 880~nm, with half--widths of 50, 50, and 70~nm, respectively. The angular scale of the speckle polarimeter camera was $20.6$~mas/pix, with the scale and orientation calibrated using observations of known binary stars. Full details of the observations are provided in Appendix~\ref{app:obslog}, Table~\ref{tab:obslog}.

The principal observable of DSP is the differential polarization visibility (DPV), defined as the ratio of the visibility of the object in orthogonal polarizations \citep{Norris2012}:
\begin{equation}
\mathcal{R}_Q(\boldsymbol{f}) = \frac{\widetilde{I}(\boldsymbol{f})+\widetilde{Q}(\boldsymbol{f})}{\widetilde{I}(\boldsymbol{f})-\widetilde{Q}(\boldsymbol{f})},\,\,\,\mathcal{R}_U(\boldsymbol{f}) = \frac{\widetilde{I}(\boldsymbol{f})+\widetilde{U}(\boldsymbol{f})}{\widetilde{I}(\boldsymbol{f})-\widetilde{U}(\boldsymbol{f})}.
\label{eq:Rdef}
\end{equation}
Here, the tilde symbol denotes the Fourier transform, $\boldsymbol{f}$ is the two--dimensional spatial frequency vector, and $I, Q, U$ are the distributions of the Stokes parameters of the object. The DPV is estimated from a series of short-exposure images obtained simultaneously in two orthogonal polarizations without correction for atmospheric distortions, using the full telescope aperture \citep{Safonov2019}. Averaging of difference--dependent quantities in Fourier space allows us to extract the polarized-light image structure close to diffraction-limited resolution.

The speckle polarimeter is equipped with a half--wave plate (HWP) that acts as a modulator. During the series acquisition, the HWP rotates continuously, with its angular speed chosen so that the detector records exactly 40~frames per HWP revolution. Before August 15, 2022, an Electron--Multiplying CCD Andor iXon 897 was used as the detector; after this date, we switched to a CMOS Hamamatsu ORCA--quest.

As long as the instrument was mounted in Nasmyth focus, its measurements were affected by instrumental polarization of the telescope, mostly generated by the tertiary mirror. Instrumental polarization effects were corrected using the method described by \citet{Safonov2019}. The instrumental polarization properties of telescope optics were  measured using observations of multiple unpolarized reference stars. In \citep{Safonov2019} we showed that instrumental polarization effect is stable on the scale of months. Thanks to differential polarimetric technique, the estimation of DPV lacks any bias due to atmospheric blur (although SNR depends on it). Therefore, the observational methodology did not include measurements of a standard star shortly before and after the scientific object.

Examples of the measurement results are presented in the first row of  Figure~\ref{fig:geometric_oneepoch}. The potential influence of interstellar polarization was neglected. In all three bands, at all epochs, we detected significant deviations of the DPV amplitude from unity and of the DPV phase from zero. The former indicates that the polarized flux is reliably resolved, while the latter confirms that it lacks central symmetry.

The Fourier transforms of the Stokes parameters $Q$, $U$ distributions in the sky can be estimated from the $\mathcal{R}_Q, \mathcal{R}_U$ measurements, assuming that the total intensity is dominated by an unpolarized point--like source \citep{Safonov2019,Safonov2025}:
\begin{equation}
\widetilde{Q}_\mathrm{e}^{\prime}(\boldsymbol{f}) = 0.5\bigl(\mathcal{R}_Q(\boldsymbol{f})-1\bigr),
\end{equation}
\begin{equation}
\widetilde{U}_\mathrm{e}^{\prime}(\boldsymbol{f}) = 0.5\bigl(\mathcal{R}_U(\boldsymbol{f})-1\bigr).
\end{equation}
Here $\widetilde{Q}^{\prime}(\boldsymbol{f})$ and $\widetilde{U}^{\prime}(\boldsymbol{f})$ are the Fourier transforms normalized by the total flux of the object. Applying the inverse Fourier transform to these quantities yields Stokes parameter maps in the sky. We applied an additional spatial filter proportional to the diffraction-limited optical transfer function of the system to reduce noise in the resulting maps. The final image is resampled four times, and the polarized intensity is calculated from the Stokes parameters, as shown in the upper right panel of Fig.~\ref{fig:geometric_oneepoch}. 

\begin{figure}[t]
  \center
  \includegraphics[width=1.0\linewidth]{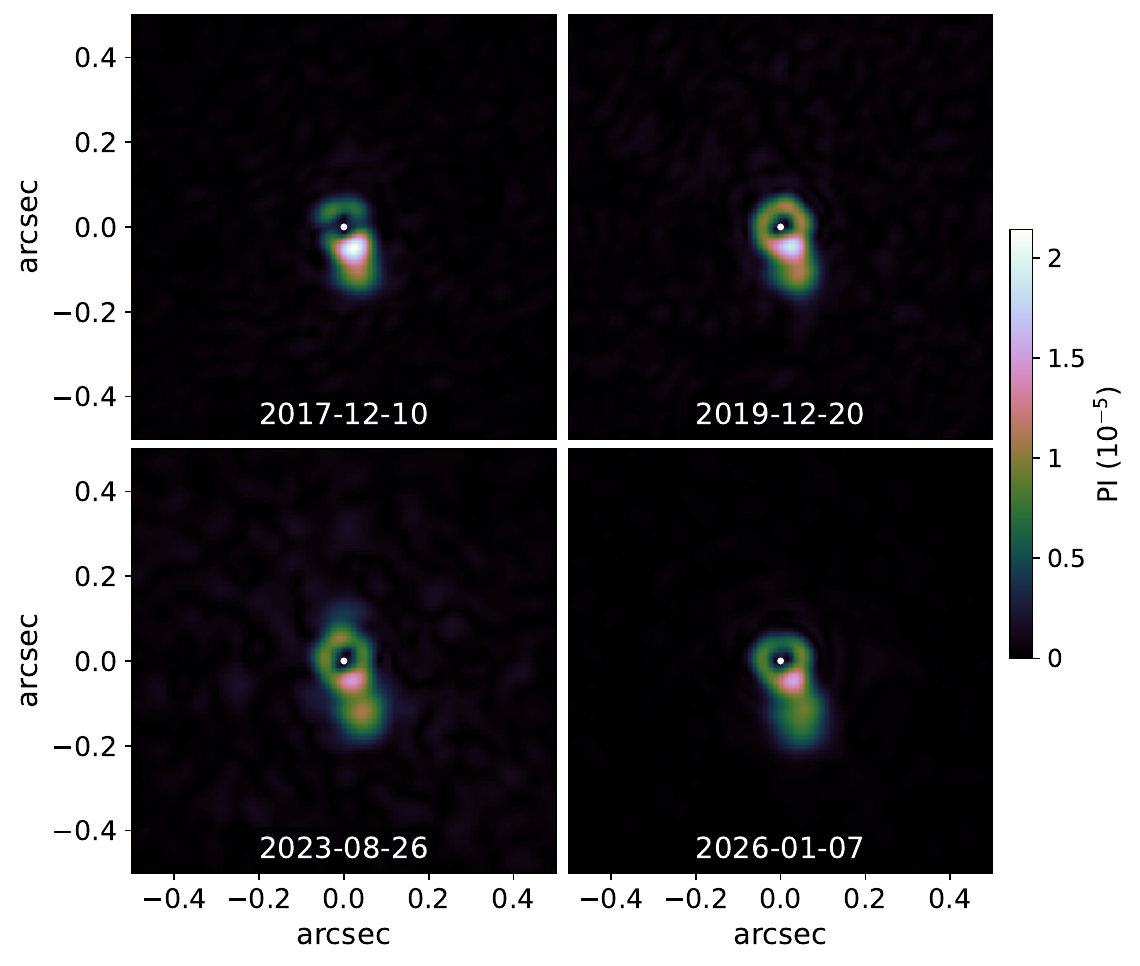}
  \caption{Reconstructed image in polarized intensity. Same as in the upper right panel of Fig.~\ref{fig:geometric_oneepoch}, four of all \nepochs epochs are given as examples. The white circle indicates expected size of stellar photosphere, which is not visible here. An animated version of this figure is available in electronic form. For the animation we interpolated pixel by pixel the polarized intensity for all epochs on an equidistant temporal grid covering the period from December 2, 2017 to August 8, 2026 with steps of $10^d$. Additional smoothing by a Gaussian kernel with $\sigma=30^d$ was applied to reduce the  residual noise. The animation also shows the AAVSO $R$ band light curve with an indicator of the current moment. The total duration of animation is 8.8~s; it shows the side cloud moving slowly away from the star while its brightness is changing randomly.}
  \label{fig:multiepoch}
\end{figure}

As long as the spatial spectra $\widetilde{Q}^{\prime}(\boldsymbol{f})$, $\widetilde{U}^{\prime}(\boldsymbol{f})$ contain information up to the frequency $D/\lambda$, the maps have a typical resolution of $\lambda/D$, ranging from $0.05^{\prime\prime}$ to $0.08^{\prime\prime}$ for our short--wave and long--wave bands, respectively. In all epochs and all bands, the polarized intensity images demonstrate a compact, partially  resolved ring surrounding the star and an elongated structure extending to $\approx0.12^{\prime\prime}$ at P.A.$\approx200^{\circ}$ (Fig.~\ref{fig:multiepoch}). We will call these features the inner envelope and the side cloud, respectively.



\section{GEOMETRIC MODEL}
\label{sec:geometric}

In this section we aim to reproduce the main features of the envelope with a simple geometric model of polarized intensity depending on a few parameters.

The model consists of two components: the inner envelope and the side cloud. Parameters with the dimension of length will be expressed in AU, assuming a distance to the object of 870~pc. The polarized intensity for the inner envelope is:
\begin{equation}
I_{p,\mathrm{env}}(r) = 
\begin{cases}
I_\star I_{0,\mathrm{env}} r^{-3}, & r_{\text{in,env}} \leq r \leq r_{\text{out,env}} \\
0, & \text{otherwise},
\end{cases}
\end{equation}
where $I_{0,\mathrm{env}}$ is determined by normalization so that the ratio of the total relative polarized flux of the envelope to the total flux of the star is $F_{p,\mathrm{env}}$. $I_\star$ is the total flux of the star. The inner radius is arbitrarily fixed at $r_{\mathrm{in,env}}=15$~AU --- the nearest distance where dust can survive, see Sec.~\ref{subs:innerenv_mcrt}. This parameter cannot be reliably determined with the angular resolution of our experiment. The outer radius $r_{\mathrm{out,env}}$ is considered as a free parameter. 

\begin{figure}[t!]
  \center
  \includegraphics[width=1.0\linewidth]{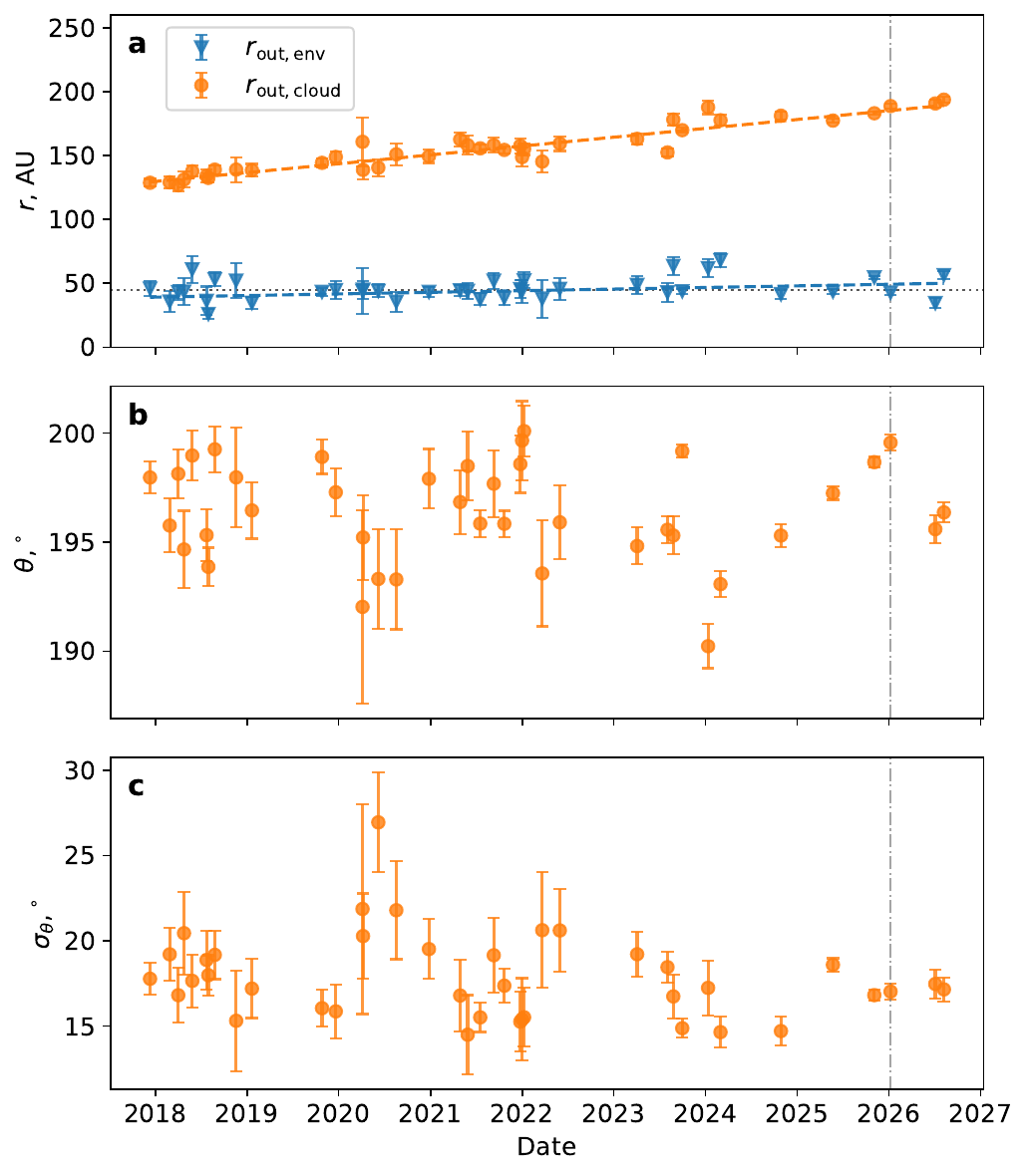}
  \caption{Results of geometric fit, panels from top to bottom. a). Outer radius of the inner envelope and outer border of the side cloud. The dashed line indicates a linear fit; for the parameters, see the text. The dotted horizontal line indicates diffraction limited resolution $\lambda/D$. b). Central P.A. of the side cloud $\theta_0$. c). Characteristic angular span of the side cloud $\sigma_\theta$. In all panels the vertical dash-dotted line indicates the epoch for which MCRT modeling of the object was conducted. The tabular data for this plot and similar data for the 550 and 880~nm bands can be found at \zenodo.}
  \label{fig:geometric_temporal_geom}
\end{figure}

The side cloud is defined in a similar way, but in a restrained angular sector with intensity decreasing away from the central P.A. $\theta_0$ of the cloud:
\begin{equation}
I_{p,\mathrm{cloud}}(r) = 
\begin{cases}
I_\star I_{0,\mathrm{cloud}} \, r^{-1} \exp\left\{-\dfrac{(\theta-\theta_0)^2}{2\sigma_\theta^2}\right\}, \\[6pt]
\quad\quad\quad r_{\text{in,cloud}} \leq r \leq r_{\text{out,cloud}} \\[4pt]
0, \\[6pt]
\quad\quad\quad \text{otherwise}.
\end{cases}
\end{equation}
The parameter $\sigma_\theta$ defining the characteristic angular span of sector from the center of the star is considered as a free parameter. $r_{\mathrm{in,cloud}}$ is fixed at 40~AU, at the approximate average outer boundary of the inner envelope, see Fig.~\ref{fig:geometric_temporal_geom}. The outer border $r_{\mathrm{out,cloud}}$ is a free parameter. $I_\mathrm{0,cloud}$ is normalized so that the total polarized flux of the side cloud relative to the total flux of the star is $F_{p,\mathrm{cloud}}$. 

Thus, the resolved geometry of the envelope is defined by these parameters: total brightness of the compact envelope $F_{p,\mathrm{env}}$, total brightness of the side cloud $F_{p,\mathrm{cloud}}$, outer radius of the inner compact envelope $r_{\mathrm{out,env}}$, outer border of the side cloud $r_{\mathrm{out,cloud}}$, the central P.A. and P.A. width of the side cloud $\theta_0$ and $\sigma_\theta$. The Stokes parameters were computed from the total polarized intensity $I_\mathrm{p} = I_\mathrm{p,env} + I_\mathrm{p,cloud}$ assuming perfect azimuthal polarization. Then we applied (\ref{eq:Rdef}) to obtain DPVs $\mathcal{R}_{Q,\mathrm{obj}}$, $\mathcal{R}_{U,\mathrm{obj}}$. 

Additionally, we allowed for non-zero net polarization of the object $q_\mathrm{tot}$, $u_\mathrm{tot}$ and the residual global slope of the phase of $\mathcal{R}$. The physical meaning of the latter quantity is half the difference of the photocenter position in orthogonal polarizations; by analogy with the spectroastrometric signal \citep{Bailey1998} we call it the polaroastrometric signal \citep{Safonov2015}. The polaroastrometric signal for the Stokes parameter $Q$ has two components: $s_{q,\mathrm{tot}}$ is along the South--North direction, and $t_{q,\mathrm{tot}}$ is along the West--East direction, with units of angle. The same applies to the Stokes parameter $U$. 

\begin{figure}[t!]
  \center
  \includegraphics[width=1.0\linewidth]{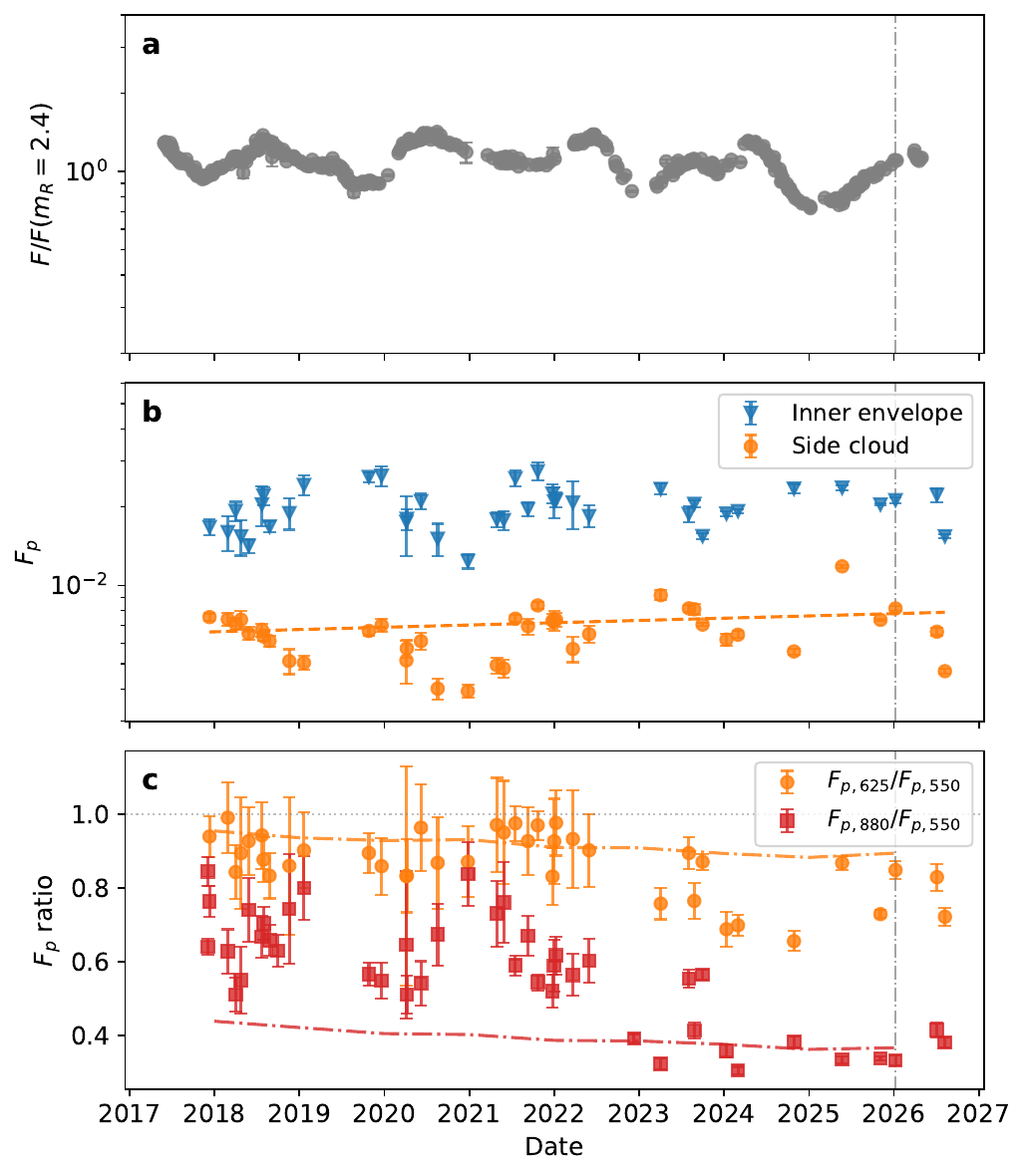}
  \caption{Results of geometric fit, panels from top to bottom. a). AAVSO light curve of \muCep in the $R$ band plotted as the flux of the star relative to the flux of an object having $m_R=2.4$. b). Total polarized flux of the inner envelope and side cloud relative to the total flux of the object. The dashed line indicates a linear fit. Panels a and b have the same ratio of upper to lower limits of the Y axis to facilitate comparison. c). Ratio of the total polarized flux in the side cloud $F_{p,\mathrm{cloud}}$ at bands 880 and 625 to the flux at band 550. Dash--dotted lines indicate colors expected from MCRT modeling of the side cloud expanding with constant velocity (see Sec.~\ref{sec:discussion}). In all panels the vertical dash-dotted line indicates the epoch for which MCRT modeling of the object was conducted. The tabular data for this plot and similar data for the 550 and 880~nm bands can be found at \zenodo.}
  \label{fig:geometric_temporal_flux}
\end{figure}

The polaroastrometric signal induced by instrumental polarization is also known as the polarimetric beam--shift  \citep{Schmid2018}. The net polarization and polaroastrometric signal can arise due to an unresolved asymmetry of the inner scattering envelope, but they may also be biased by imperfect correction for instrumental polarization; thus, we do not consider them here as carrying astrophysical information.

The resulting geometric model of DPV is:
\begin{equation}
\begin{split}
\mathcal{R}_{Q,\mathrm{geom}}(f_x,f_y) = \mathcal{R}_{Q,\mathrm{obj}}(f_x,f_y) + 2q_\mathrm{tot} + \\ + i4\pi(s_{q,\mathrm{tot}}f_x + t_{q,\mathrm{tot}}f_y),
\end{split}
\end{equation}
\begin{equation}
\begin{split}
\mathcal{R}_{U,\mathrm{geom}}(f_x,f_y) = \mathcal{R}_{U,\mathrm{obj}}(f_x,f_y) + 2u_\mathrm{tot} + \\ + i4\pi(s_{u,\mathrm{tot}}f_x + t_{u,\mathrm{tot}}f_y).
\end{split}
\end{equation}

For each epoch and each band we determined a set of parameters $F_{p,\mathrm{env}}$, $F_{p,\mathrm{cloud}}$, $r_{\mathrm{out,env}}$, $r_{\mathrm{out,cloud}}$, $\theta_0$, $q_\mathrm{tot}$, $u_\mathrm{tot}, s_{q,\mathrm{tot}},s_{u,\mathrm{tot}},t_{q,\mathrm{tot}},t_{u,\mathrm{tot}}$ by minimizing the sum of the normalized squared deviations of $\mathcal{R}_{Q,\mathrm{geom}}$ and $\mathcal{R}_{U,\mathrm{geom}}$ from the observed ones in the region $f<0.6f_c$. Minimization was conducted using the Python library {\tt scipy} with the {\tt least$\_$squares} method \citep{Virtanen2020}. An example of the approximation for epoch of January 7, 2026 is presented in Fig.~\ref{fig:geometric_oneepoch}. The figure clearly demonstrates that the geometric model reproduces the inner envelope and side cloud morphology reasonably well, with $\chi_r^2=2.8$. For this particular observation, we also conducted Markov Chain Monte Carlo (MCMC) sampling of the posterior probabilities of the parameters mentioned above; the results can be found in Appendix~\ref{app:corner}, Fig.~\ref{fig:geom_corner}. 

The results of this approximation for each observational epoch in the 625~nm band are presented in Figs.~\ref{fig:geometric_temporal_geom} and \ref{fig:geometric_temporal_flux}. The outer edge of the side cloud clearly travels away from the star with constant velocity. The velocity projection on the sky is $V_{\mathrm{sky,cloud}}=\,$\Vskycloud. Extrapolating the linear trend backward in time, one can argue that the generation of the cloud started at $\cloudtzero$. At the same time, the outer edge of the inner envelope moves much more slowly or even remains stationary. A formal linear approximation gives a velocity that is only marginally positive: \Vskyinner. Note that $r_\mathrm{out,env}$ is comparable to angular resolution of our observation (see dotted horizontal line in Fig.~\ref{fig:geometric_temporal_geom}b). The value of $r_\mathrm{out,env}$ should be interpreted strictly in the context of adopted geometric model. The central P.A. and width of the side cloud do not show any clear trend, with average values of $198^{\circ}$ and $17^{\circ}$, respectively.

The polarized fluxes of both the inner envelope $F_{p,\mathrm{env}}$ and the side cloud $F_{p,\mathrm{cloud}}$ relative to the total flux of the star change in time on a characteristic scale of $300-500^{d}$. $F_{p,\mathrm{env}}$ is clearly correlated with $F_{p,\mathrm{cloud}}$, except for the period between late 2017 and early 2019, when a striking anticorrelation was present. In Fig.~\ref{fig:geometric_temporal_flux}, in the upper panel, we also plotted the R-band light curve of the object retrieved from the AAVSO database. $F_{p,\mathrm{cloud}}$ shows a vague anticorrelation with the total flux of the star, sometimes lagging behind.

The geometric approximation was also conducted for data obtained in the 550 and 880~nm bands. The ratios $F_{p,\mathrm{880}}/F_{p,\mathrm{550}}$ and $F_{p,\mathrm{625}}/F_{p,\mathrm{550}}$, representing the ``colors'' of the side cloud, are presented as a function of time in the bottom panel of Fig.~\ref{fig:geometric_temporal_flux}. Firstly, the change in color is much smaller than the overall change in side cloud brightness. A second obvious feature is the smaller modulation of the side cloud brightness at longer wavelengths. In other words, the side cloud is redder when it becomes fainter. A final aspect is the gradual shift of colors toward bluer values with time, which is quite intriguing and will be discussed later.

\begin{deluxetable*}{ccccccc}[ht]
\caption{
Results of the approximation of the SED and DPV observations using radiation transfer modeling.
\label{tab:mcrt_approx}}
\tablewidth{0pt}
\tablehead{   & \multicolumn{2}{c}{inner envelope} & \multicolumn{2}{c}{inner envelope +}  & \multicolumn{2}{c}{inner envelope + } \\
              & \multicolumn{2}{c}{}               & \multicolumn{2}{c}{side cloud}        & \multicolumn{2}{c}{side cloud + } \\
              & \multicolumn{2}{c}{}               & \multicolumn{2}{c}{}                  & \multicolumn{2}{c}{shell} \\
\colhead{parameter} & \colhead{prior}  & \colhead{optimal}      & \colhead{prior} & \colhead{optimal} & \colhead{prior} & \colhead{optimal} \\
\colhead{(1)} & \colhead{(2)}  & \colhead{(3)}      & \colhead{(4)} & \colhead{(5)} & \colhead{(6)} & \colhead{(7)}}
\startdata
$d_\mathrm{out,env}$, AU & $[20,80]$ & $34\substack{+4 \\ -5}$ & 34  &       & 34     &  \\
$a_\mathrm{min,cor}$, $\mu$m & $[0.001,0.2]$ & $0.047\substack{+0.054 \\ -0.031}$ & 0.047  &       & 0.047     &  \\
$a_\mathrm{max,cor}$, $\mu$m & $[0.05,0.6]$ & $0.147\substack{+0.011 \\ -0.017}$ & 0.147  &       & 0.147     &  \\
$\tau_{\mathrm{env}}$ & $[0.08,0.6]$ & $0.184\substack{+0.024 \\ -0.021}$ & 0.184  &       & 0.184     &  \\
\hline
$\alpha_\mathrm{cloud}$ & --- & --- & $[-2,1]$  &  $-0.05\substack{+0.18 \\ -0.15}$    &   -0.05     &  \\
$d_\mathrm{in,cloud}$, AU & --- & --- & $[15,80]$  &  $61\substack{+4 \\ -3}$     &   61     &  \\
$d_\mathrm{out,cloud}$, AU & --- & --- & $[100,350]$  &  $198\substack{+7 \\ -7}$     &   198     &  \\
$\sigma_\phi$, $^{\circ}$ & --- & --- & $[5,35]$  &  $12.2\substack{+0.4 \\ -0.4}$     &   12.2     &  \\
$a_\mathrm{min,cloud}$, $\mu$m & --- & --- & $[0.001,0.2]$  &  $0.031\substack{+0.025 \\ -0.017}$     & 0.031     &  \\
$a_\mathrm{max,cloud}$, $\mu$m & --- & --- & $[0.12,0.4]$  &  $0.137\substack{+0.004 \\ -0.005}$     & 0.137     &  \\
$\tau_{\mathrm{cloud}}$      & --- & --- & $[0.3,5.1]$  &  $1.7\substack{+0.2 \\ -0.2}$  & 1.7     &  \\
\hline
$\alpha_{\mathrm{shell}}$      & --- & --- & ---          &   ---                             & $[-2,-1]$     & $-1.70\substack{+0.07 \\ -0.06}$ \\
$a_\mathrm{min,shell}$, $\mu$m      & --- & --- & ---          &   ---                             & $[0.001,0.2]$     & $0.014\substack{+0.005 \\ -0.006}$ \\
$a_\mathrm{max,shell}$, $\mu$m      & --- & --- & ---          &   ---                             & $[0.1,5.0]$     & $0.34\substack{+0.02 \\ -0.01}$ \\
$\tau_{\mathrm{shell}}$      & --- & --- & ---          &   ---                             & $[0.2,0.5]$     & $0.29\substack{+0.01 \\ -0.03}$ \\
\hline
\hline
\multicolumn{7}{c}{SED residual} \\
$\xi^2$ & \multicolumn{2}{c}{0.31} & \multicolumn{2}{c}{0.28} & \multicolumn{2}{c}{0.03} \\
\multicolumn{7}{c}{DPV residual} \\
frequency range & \multicolumn{2}{c}{$[0.4, 0.9]f_c$} & \multicolumn{2}{c}{$[0.05, 0.4]f_c$} & \multicolumn{2}{c}{$[0.01, 0.1]f_c$} \\
$\chi_r^2$, 550 nm      & \multicolumn{2}{c}{0.98} & \multicolumn{2}{c}{1.38} & \multicolumn{2}{c}{11.20} \\
$\chi_r^2$, 625 nm      & \multicolumn{2}{c}{1.56} & \multicolumn{2}{c}{1.82} & \multicolumn{2}{c}{18.12} \\
$\chi_r^2$, 550 nm      & \multicolumn{2}{c}{2.35} & \multicolumn{2}{c}{2.50} & \multicolumn{2}{c}{51.12} \\
frequency range & \multicolumn{2}{c}{$[0.05, 0.9]f_c$} & \multicolumn{2}{c}{$[0.05, 0.9]f_c$} & \multicolumn{2}{c}{$[0.05, 0.9]f_c$} \\
$\chi_r^2$, 550 nm      & \multicolumn{2}{c}{3.52} & \multicolumn{2}{c}{1.15} & \multicolumn{2}{c}{1.17} \\
$\chi_r^2$, 625 nm      & \multicolumn{2}{c}{4.51} & \multicolumn{2}{c}{1.65} & \multicolumn{2}{c}{1.71} \\
$\chi_r^2$, 550 nm      & \multicolumn{2}{c}{3.88} & \multicolumn{2}{c}{2.43} & \multicolumn{2}{c}{2.61} \\
\enddata
\tablecomments{The upper section of the table contains the priors and optimal values of parameters obtained by the MCMC sampling. The lower section contains the residuals. The second and third columns corresponds to the model of the inner envelope (Sec.~\ref{subs:innerenv_mcrt}). The fourth and fifth columns --- to the model of the inner envelope and side cloud (Sec.~\ref{subs:sidecloud_mcrt}). The sixth and seventh columns --- to the model of the inner envelope, side cloud, and shell (Sec.~\ref{subs:outershell_mcrt}). DPV residuals are given first for the restricted frequency range used for fitting that model and the second one to the full range $0.05f_c<|f|<0.9f_c$. For DPV the residuals are $\chi^2_\mathrm{r}$ statistic, for SED it is averaged relative deviation squared $\xi^2$.}
\end{deluxetable*}



\section{RADIATIVE TRANSFER MODEL}
\label{sec:mcrt}

As we discussed in the previous section, the relative brightnesses of the side cloud and inner envelope show quite significant variations in time, with a peak--to--peak amplitude of $\approx2.5$. This behavior could be due to the fact that the inner envelope and the side cloud provide different perspectives on the irregular, variable photosphere of the star. The former integrates radiation over a ring lying in the sky plane, while the latter intercepts radiation from a more distinct direction. Another possible explanation is dust density variations.

In the current section, we aim to construct a physical model of the source, focusing on the properties of the circumstellar dust.  For this purpose, we consider an observation taken on January 7, 2026, as having an average relative brightness of the side cloud and a reasonably high SNR. As can be seen from Fig.~\ref{fig:geometric_temporal_flux}, this observation lies on the formal linear trend of the relative brightness of the side cloud.

For interpretation, we adopt the following strategy. We start by constraining the parameters of the inner compact envelope using DPV measurements at frequencies $>0.4f_c$. These frequencies correspond to spatial scales of $\lesssim0.1^{\arcsec}$ and are not affected by other dust components. Then, the model of the side cloud is built on the basis of DPV measurements at frequencies from 0.05 to $0.4f_\mathrm{c}$ (spatial scales $0.1-0.5^{\prime\prime}$). Finally, we determine the parameters of the envelope at larger distances from the star, for which we employ the SED and DPV information at frequencies $<0.05f_\mathrm{c}$ (spatial scales $\gtrsim1^{\prime\prime}$). 

For the simulation, we use the Monte Carlo radiation transfer (MCRT) software RADMC3D \citep{Dullemond2012}. RADMC3D simulates the generation of virtual photons and their interaction with matter, including absorption and scattering. It takes into account the change in polarization state during scattering, which is critical for the current study. The optical properties of the dust are calculated using the {\tt optool} software \citep{Dominik2021}. We model the star as a sphere with a radius of $8.95$~AU and a luminosity of $3.7\times10^5 L_\odot$\footnote{The luminosity is set slightly higher than in \citep{Levesque2005} for better agreement with the SED.}. The spectrum of the star, of spectral type M2I, is taken from the atlas by \citet{Pickles1998} ($T_\mathrm{eff}=3750~K$).

The outputs of RADMC3D --- maps of Stokes parameters $I, Q, U$ --- are used to calculate the DPV according to equation (\ref{eq:Rdef}). We consider only linear polarization here. For comparison of the DPVs modeled in this way with the observed ones, we apply the approach developed earlier for the interpretation of observations of the carbon Mira V~Cyg in \citep{Safonov2025}. 

The physical model of the source is defined by several parameters constituting the vector $\boldsymbol{\mathrm{\theta}}$. The likelihood of the observation vector $\mathbf{D}$ given $\boldsymbol{\mathrm{\theta}}$ is:
\begin{equation}\label{eq:likelihood}
\begin{split}
p(\boldsymbol{\mathrm{D}}|\boldsymbol{\mathrm{\theta}},\boldsymbol{\mathrm{\theta}}_N) = & \frac{1}{\sqrt{(2\pi)^{L} \det(\mathrm{C}(\boldsymbol{\mathrm{\theta}}_N))}}\cdot \\ & \cdot\exp\biggl(-\frac{1}{2} \boldsymbol{\mathrm{R}}^T \mathrm{C}(\boldsymbol{\mathrm{\theta}}_N)^{-1}\boldsymbol{\mathrm{R}}\biggr).
\end{split}
\end{equation}
Here $\mathbf{R}$ is the deviation of the observations $\mathbf{D}$ from the values predicted by the physical model $\mathbf{M}(\boldsymbol{\mathrm{\theta}})$. The noise is modeled as a Gaussian process with a covariance matrix $\mathrm{C}(\boldsymbol{\mathrm{\theta}}_N)$ parameterized by the vector $\boldsymbol{\mathrm{\theta}}_N$. Noise characteristics of DPV were determined from the data. The SED noise description is less straightforward, because the SED is estimated from different sources. We assumed that it has constant relative error of 10\%. We discuss the approach to modeling of noise of DPV and SED in paper \citep{Safonov2025}. $L$ is the number of data points.

The posterior probability for $\boldsymbol{\mathrm{\theta}}$ given the observables $\boldsymbol{\mathrm{D}}$ is expressed using Bayes' theorem:
\begin{equation}
p(\boldsymbol{\mathrm{\theta}}|\boldsymbol{\mathrm{D}}) = \frac{p(\boldsymbol{\mathrm{D}}|\boldsymbol{\mathrm{\theta}}) p(\boldsymbol{\mathrm{\theta}})}{p(\boldsymbol{\mathrm{D}})},
\label{eq:BayesTheorem}
\end{equation}
where $p(\boldsymbol{\mathrm{\theta}})$ is the prior probability of the parameters $\boldsymbol{\mathrm{\theta}}$. Here, we assume uniform priors for all parameters. We sample $p(\boldsymbol{\mathrm{\theta}}|\boldsymbol{\mathrm{D}})$ using a MCMC algorithm in order to obtain the optimal values and uncertainties of the parameters $\boldsymbol{\mathrm{\theta}}$.

\subsection{Inner envelope}
\label{subs:innerenv_mcrt}

For the solar--like chemical composition, corundum \corundum is expected to condense into solid phase earlier than other species, at temperatures as high as $1600-1700$ K \citep{Gail2020,Gupta2020,Boulangier2019}. For the O-rich AGB star $o$~Ceti, depletion of AlO gas was reported by \citet{Kaminski2016} at $1-2$ stellar radii from the photosphere. The SED of the similar object W~Hya provides evidence of corundum dust \citep{Khouri2015}. These findings support the hypothesis that corundum dust is actively formed in the atmospheres of O-rich AGB stars. For RSG atmospheres, which have similar composition and physical conditions, a compact cloud of corundum dust surrounding the star is also expected \citep{Gail2020}. Some RSGs have indeed been reported to have a dust envelope at distances of $\approx1R_\star$ from the photosphere, where only corundum can survive: $\alpha$~Sco \citep{Cannon2021}, $\alpha$~Ori \citep{Kervella2016b,Haubois2023,Safonov2020}. It is noteworthy that the inner envelope of an RSG may also contain dust consisting of Ca-- and Ti--bearing minerals \citep{Gupta2020}. However, here we make the simplifying assumption that the inner dust cloud described in the previous section is made entirely of corundum.

The optical properties of corundum were taken from \citep{Koike1995}. We assumed that the dependence of density on distance from the star's center follows a power law. The exponent of the power law was fixed at a value of $-2$, which is characteristic for a steady mass--loss wind. This law has been used to model RSGs by e.g. \citet{Fok2012,Ohnaka2014}. As we show below, this assumption does not hold for the inner envelope of \muCep; in our observation we lack the spatial resolution to constrain the power--law exponent reliably. 

Similarly, the inner edge was set at $d_\mathrm{in,env}=15$~AU, while the outer edge $d_\mathrm{out,env}$ was allowed to vary. The dust particle radii in our model follow a power law with an exponent of $-3.5$ \citep{Mathis1977}. The lower and upper boundaries of the radius distribution $a_\mathrm{min,cor}$ and $a_\mathrm{max,cor}$ were variable parameters. Finally, the density was normalized by the optical depth $\tau_\mathrm{env}$ at $\lambda=0.5$~$\mu$m, which was the fourth and final free parameter. The parameters and their allowed ranges are listed in Table~\ref{tab:mcrt_approx}.

To constrain the parameters $a_\mathrm{min,cor}$, $a_\mathrm{max,cor}$, $d_\mathrm{out,env}$, and $\tau_\mathrm{env}$ we employed MCMC fitting of the DPV measurements at 550, 625 and 880 nm. The parameter space was sampled by 20 walkers, each performing 1745 iterations to sample the posterior probability. The chains reached convergence after approximately 250 iterations. For the construction of the posterior distributions, last 60\% of the posterior samples were used. The posterior distribution is presented in Appendix~\ref{app:corner}, Fig.~\ref{fig:env_mcrt_corner}a. The final residuals are presented in the lower section of Table~\ref{tab:mcrt_approx}, separately for each band. We give residuals estimated over the fitted region and whole Fourier space. For example, in band 625 $\chi_r^2$ in fitted region is 1.56, which indicates reasonable quality of fit. The optimal parameter values and $1\sigma$ uncertainties are summarized in column 3 of Table~\ref{tab:mcrt_approx}. 

\begin{figure}[t!]
  \center
  \includegraphics[width=1.0\linewidth]{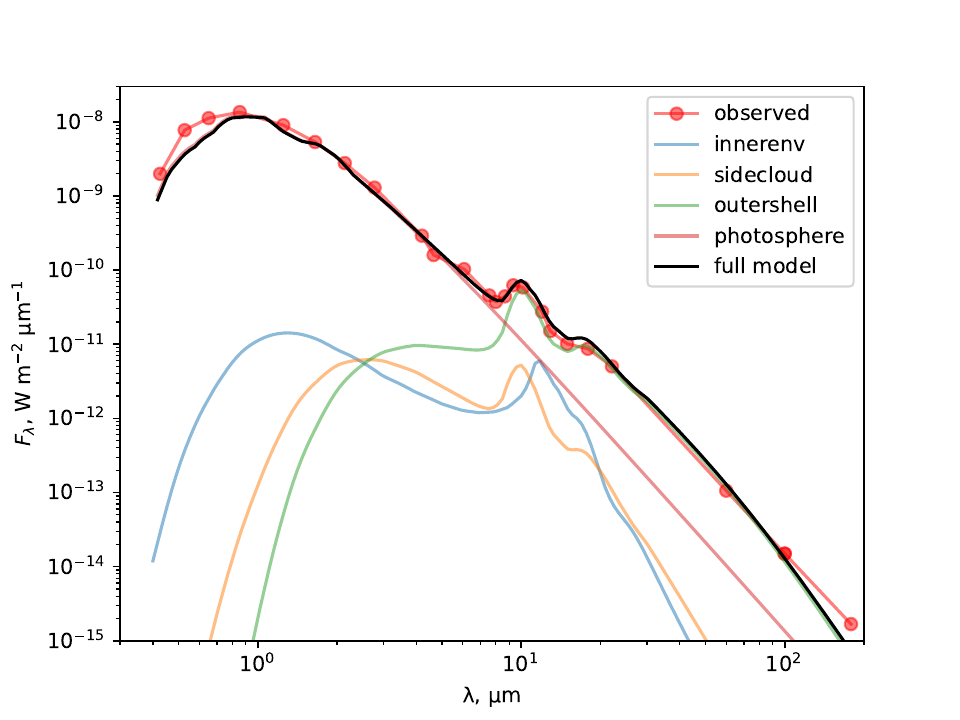}
  \caption{Models of \muCep SED. The black line with filled circles indicates the observed SED. The data are corrected for interstellar extinction.}
  \label{fig:SEDmodel}
\end{figure}

The SED of the inner envelope is shown in Fig.~\ref{fig:SEDmodel}. It is evident that the contribution of this dusty component to the total SED of the object is very minor. Because of that the SED was not used for constraining its parameters. 

\begin{figure}[t!]
  \center
  \includegraphics[width=0.95\linewidth]{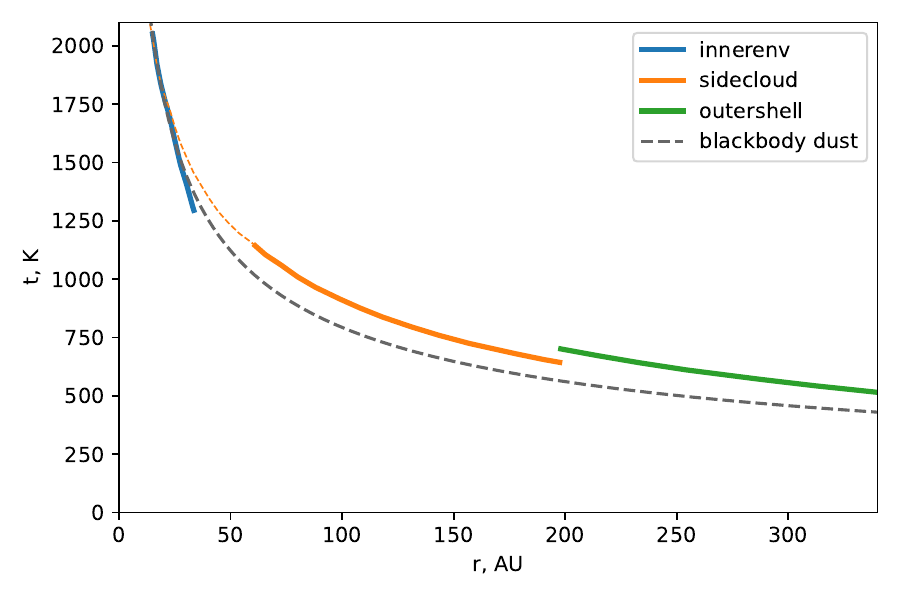}
  \caption{Temperature profile from RADMC3D simulation. Note that the temperature has a discontinuity between the components of the envelope because they have different dust optical properties. Thin dashed line indicates the temperature profile which would have silicates of side cloud at distances closer than 61 AU from the star. The equilibrium temperature of black body dust is included for reference as a black dashed line.}
  \label{fig:mcrt_temp}
\end{figure}

The temperature profile of the inner envelope is shown in Fig.~\ref{fig:mcrt_temp}. The dust temperature reaches nearly 2000 K at the adopted inner boundary and decreases rapidly with distance from the star. Although this temperature is higher than the typical condensation temperatures of corundum ($1600-1700$~K), \citet{Boulangier2019} demonstrated that corundum dust can form at temperatures as high as 2400~K under the conditions considered in their model of AGB stellar winds. Thus, the presence of corundum dust at temperatures around 2000 K cannot be excluded. We also note that the inner radius of 15 AU was fixed rather than constrained by the observations or condensation modeling, and should not necessarily be interpreted as the actual condensation radius. The expected temperature of corundum dust at the observed outer boundary of the inner cloud is 1280~K. At this location the silicates considered in the next section would have temperature of 1450~K. This temperature is significantly higher than required for silicates survival \citep{Gail2020}, hence the inner envelope is likely to consist entirely of corundum. The total dust mass in the inner cloud is \Mdustinner.




\subsection{Side cloud}
\label{subs:sidecloud_mcrt}

For the dust chemical composition of the side cloud, we used warm O--deficient silicates, which were considered earlier by \citet{Shenoy2016} for modeling the SED of \muCep. These amorphous, non-stoichiometric Mg silicates with metallic Fe inclusions were proposed by \citet{Ossenkopf1992} for modeling the SED of dusty circumstellar outflows of O--type Mira stars. The dust particle radii are distributed according to a power law from $a_\mathrm{min,cloud}$ to $a_\mathrm{max,cloud}$ with an exponent of $-3.5$. 

The 3D density distribution was modeled with the following simple shape:
\begin{equation}
\rho(d,\phi) = 
\begin{cases}
\rho_{0,\mathrm{cloud}} \, d^{\alpha_\mathrm{cloud}} \exp\left\{-\dfrac{\phi^2}{2\sigma_\phi^2}\right\}, \\[6pt]
\quad\quad\quad d_{\text{in,cloud}} \leq d \leq d_{\text{out,cloud}}, \\[4pt]
\quad\quad\quad \phi \leq \phi_{\text{out,cloud}} \\[4pt]
0, \\[6pt]
\quad\quad\quad \text{otherwise}.
\end{cases}
\end{equation}
Here $d$ is the distance from the star's center, $\phi$ is the angle between the side cloud symmetry axis and the radius vector. The exponent $\alpha$ defines how the density decreases with distance. The inner and outer edges $d_{\text{in,cloud}}$, $d_{\text{out,cloud}}$ are considered to be free parameters. $\sigma_\phi$  defines the collimation of the outflow, it was considered as a free parameter. $\phi_\mathrm{out,cloud}$ sets the region where dust density is non--zero. When it is large enough $\phi_\mathrm{out,cloud}\gg\sigma_\phi$, it does not affect the appearance of the model. We fixed $\phi_\mathrm{out,cloud}=65^{\circ}$. The position angle of the cloud symmetry axis was set to $200^{\circ}$, as defined by the geometric fit for the considered epoch. The normalization constant $\rho_{0,\mathrm{cloud}}$ is set by the optical depth at $\lambda=0.5~\mu$m computed along the symmetry axis of the cloud. In total, we have seven free parameters in the model; they are summarized in Table~\ref{tab:mcrt_approx} along with their allowed ranges.

With the given data set, it is difficult to determine the inclination of the cloud symmetry axis with respect to the line--of--sight. However, from geometric modeling of the multi--epoch data we know that the velocity projection on the sky plane is \Vskycloud. This agrees well with the terminal wind velocity determined from CO line kinematics \citep{De_Beck2010}: 35 km$\cdot$s$^{-1}$. Therefore, in what follows, we assume that the side cloud lies in the sky plane.

As in the previous section, we used MCMC to fit the DPV observations in the 550, 625, and 880~nm bands obtained on January 7, 2026. The region of Fourier space $0.05f_c<|f|<0.45f_c$ was used to compute the residual. 20 walkers sampled the posterior probability, each collecting 1700 samples; the last 60\% of them were employed in the final estimate. The resulting posterior probability is shown in Appendix~\ref{app:corner}, in Fig.~\ref{fig:env_mcrt_corner}b. The residuals are presented in the lower section of Table~\ref{tab:mcrt_approx}. The optimal parameter values and 1$\sigma$ uncertainties are presented in column 5 of Table~\ref{tab:mcrt_approx}.

\begin{figure}[t!]
  \center
  \includegraphics[width=0.95\linewidth]{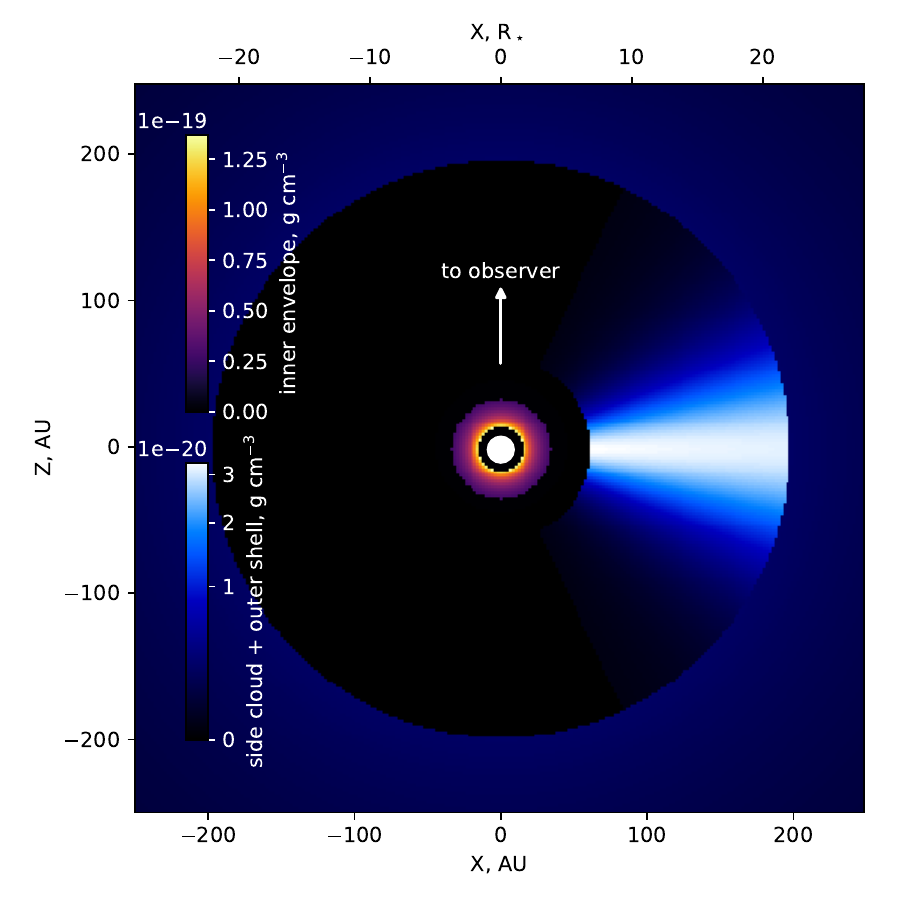}
  \caption{Density section of the model. The white circle indicates the photosphere. Shades of yellow to violet correspond to the inner envelope, which consists of corundum dust. Shades of blue correspond to the side cloud and the outer shell, which consist of silicate dust.}
  \label{fig:mcrt_density}
\end{figure}

The density distribution and temperature profile in the side cloud are shown in Figs.~\ref{fig:mcrt_density}~and~\ref{fig:mcrt_temp}, respectively. One can see that the temperature of dust at the inner edge of the side cloud is $1000~K$, which is compatible with the existence of solid silicates \citep{Gail2020}.


The total mass of dust in the side cloud is \Mdustside, which yields a gas mass of \Mgasside, assuming a dust-to-gas mass ratio of $\psi=1/284$ (see Sec.~\ref{sec:radpressure}). The exponent of the radial density dependence, $\alpha_\mathrm{cloud}=-0.05\pm0.15$, clearly indicates that the mass loss rate in the side cloud decreases with time. While at the outer edge it is $1.4\times10^{-8}~M_\odot$yr$^{-1}$, at the inner edge it is $\approx9$ times lower.

The thermal radiation of the side cloud affects the total SED only slightly, as one can see from Fig.~\ref{fig:SEDmodel}. As for the inner envelope, the SED cannot provide any useful information for modeling this structure.


\subsection{Outer shell}
\label{subs:outershell_mcrt}

As we have just shown, the inner envelope and the side cloud cannot explain the 10~$\mu$m and 18~$\mu$m silicate features in the SED. In this section we introduce an additional, colder dusty shell to construct a model describing the whole set of observational data. This outer shell should reproduce the SED. In DPV it should manifest itself as a signal at the lowest frequencies. In the meantime we know that there is no detectable scattering envelope signature in this region of DPV. Thus, we search for a model of an outer shell that is {\it not visible} in our DPV data.

\begin{figure*}[ht]
  \center
  \begin{flushleft}
  \includegraphics[width=1.0\linewidth]{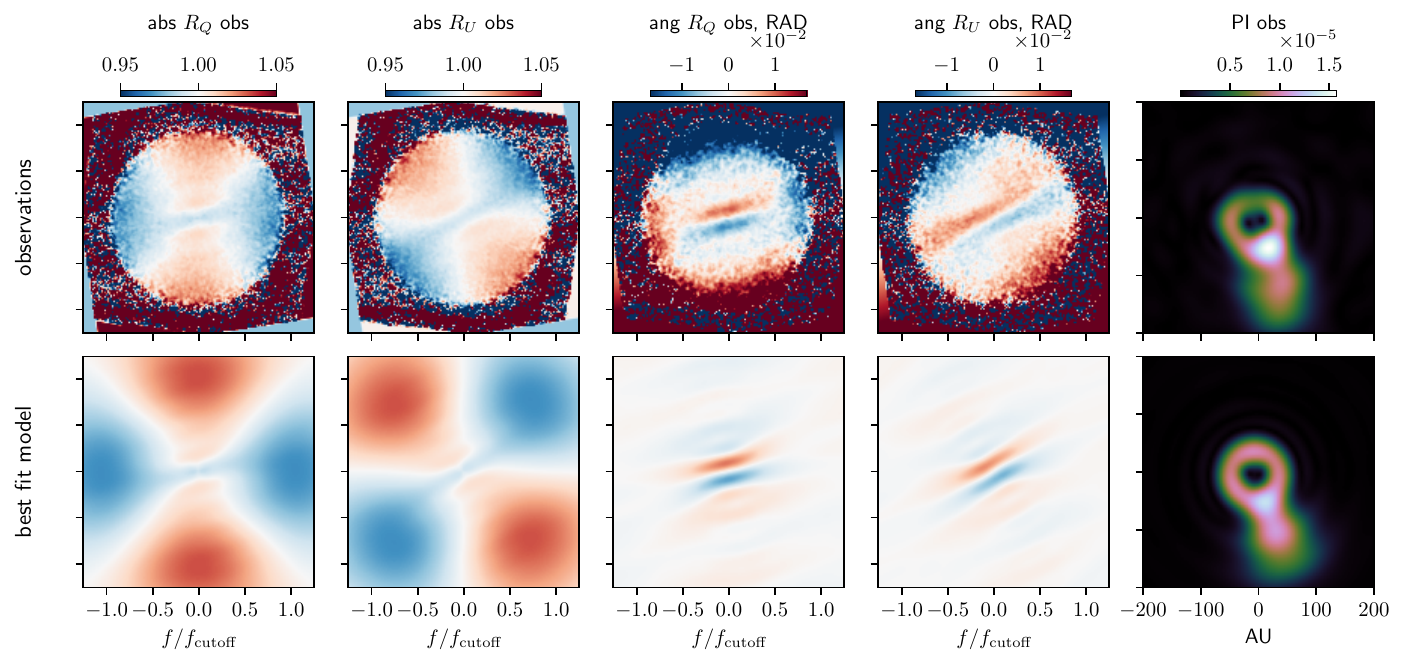}\\[-26pt]
  \includegraphics[width=0.8\linewidth]{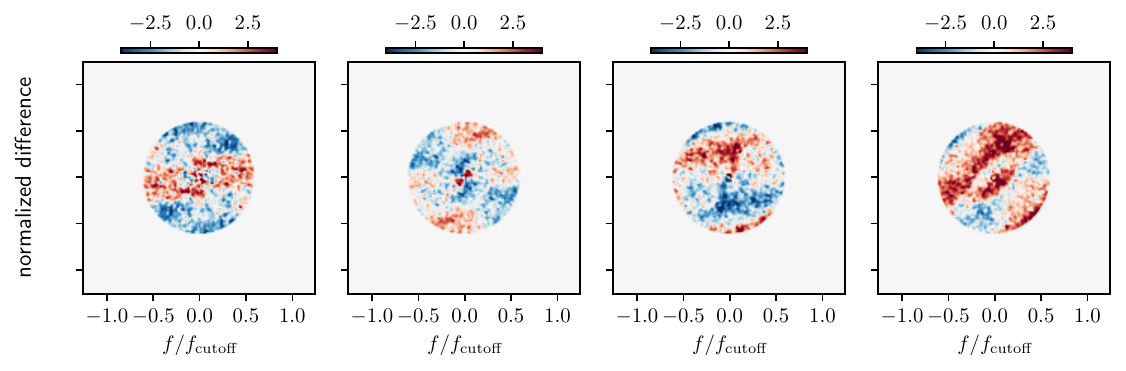}
  \end{flushleft}  
  \caption{Fitting of the DSP observation obtained on January 7, 2026, at the 625~nm band with the MCRT model of the inner envelope and side cloud, Sec.~\ref{subs:sidecloud_mcrt}. Rows from top to bottom: observations, model, difference normalized by the error of the observations. Columns: DPV components $|\mathcal{R}_Q|$, $|\mathcal{R}_U|$, $\mathrm{arg}\mathcal{R}_Q$, $\mathrm{arg}\mathcal{R}_Q$, and an image in polarized intensity $I_p$, reconstructed from the DPV reduced for total polarization and total polaroastrometric signal. The spatial frequency normalized by the cutoff frequency is along the axes. In all panels, North is up, East is to the left.}
  \label{fig:mcrt_oneepoch}
\end{figure*}

As a starting point for the outer shell we consider a modified version of the spherically symmetric dust cloud proposed by \citet{Shenoy2016}. The inner edge is fixed at 198~AU --- the outer edge of the side cloud (compare this to 96~AU of \citep{Shenoy2016}). Following \citet{Shenoy2016}, for the outer edge of the shell we adopt 96000~AU, and for the dust material we take warm O--deficient silicates. The dust particle radius distribution is a power law with an exponent fixed at $-3.5$. The free parameters include the lower and upper boundaries of the dust radius distribution $a_\mathrm{min,shell}$, $a_\mathrm{max,shell}$, exponent of density dependence on distance to the star $\alpha_\mathrm{shell}$, and optical depth at $\lambda=0.5~\mu$m: $\tau_\mathrm{shell}$. The other components of the circumstellar environment --- inner envelope and side cloud --- were included with fixed parameters (Table~\ref{tab:mcrt_approx}).

We used MCMC to fit the SED (Section~\ref{subs:SED}) and the DPV in the 625~nm band obtained on January 7, 2026. This time we search for the absence of a signal; therefore, we considered only the band where the scattered--light signal has the highest SNR. The region of Fourier space $0.01f_c<|f|<0.1f_c$ was used to compute the residual. 20 walkers sampled the posterior probability, each collecting 1700 measurements; the last 50\% of them were employed in the final estimate. The resulting posterior probability can be found in Appendix~\ref{app:corner}, Fig.~\ref{fig:side_mcrt_corner}. 

The residuals are presented in the lower section of Table~\ref{tab:mcrt_approx}. $\chi_r^2$ for the frequency region $0.01f_c<f<0.1fc$ is large even for the optimal model because the noise estimation there is not reliable and is likely to be underestimated. The full residual excludes this central part of Fourier space, its values for the final model are $\chi_r^2=1.17, 1.17, 2.61$ for bands 550, 625, and 880, respectively. Note that the residual is slightly higher than for models without the outer shell. Nevertheless, the outer shell is strongly favored by SED. For the SED, we define the residual as an average relative deviation squared $\xi^2=<((\mathrm{SED}_\mathrm{obs}-\mathrm{SED}_\mathrm{mod})/\mathrm{SED}_\mathrm{obs})^2>$. One can see that with the outer shell $\xi^2$ is indeed ten times smaller than for any model without it. 

The optimal parameter values and 1$\sigma$ uncertainties are presented in column 7 of Table~\ref{tab:mcrt_approx}. The total dust mass in the outer shell is \Mdustshell, which corresponds to a gas mass of \Mgasshell, adopting $\psi=1/284$. With dynamic age of the outer shell of 13000~yr \citep{Shenoy2016}, average gas mass loss rate is $1.8\times10^{-5} M_\odot$yr$^{-1}$. This is $4.5$ times higher than the number estimated by \citet{Shenoy2016}, most of the difference comes from the fact that they used dust--to--gas mass ratio $\psi=1/100$. Our estimation places \muCep in the middle of range of mass loss rates of RSGs with $\log L_\star\approx5.5$ \citep{MauronJosselin2011}. We confirm earlier result by \citep{Shenoy2016} that there is significant decrease in mass loss rate in time, at the inner boundary of the outer shell gas mass loss is $3.7\times10^{-6}M_\odot$yr$^{-1}$.

The SED of the full model fits the observed SED fairly well (Fig.~\ref{fig:SEDmodel}); both the continuum and the emission features are reproduced. There is a slight inconsistency at visual wavelengths, which may be due to the variability of the source. The outer shell dominates the radiation of the object for wavelengths $\lambda>9~\mu$m.

We note that since we do not have spatially resolved data on the outer shell, we cannot exclude that it has a clumpy structure. Moreover, according to the observations by \citet{Montarges2019}, it is very likely.

The comparison of the DPV predicted by the final model consisting of the inner envelope, side cloud, and outer shell with the observed one is presented in Fig.~\ref{fig:mcrt_oneepoch}.

\section{RADIATIVE PRESSURE}
\label{sec:radpressure}

In this section, we compare the radiative pressure experienced by dust particles with the gravitational force acting on the gas--dust mixture. As was discussed previously, by e.g. \citet{Gail2020}, dust and gas are dynamically coupled in the conditions of an RSG atmosphere. This means, in particular, that small and large dust particles are coupled to each other through the gas. Although complex drift dynamics can arise in such situations \citep{Steinwandel2022}, we leave the corresponding analysis for future work and resort here to the assumption of absolute coupling.

The dust opacity (cross section per unit mass) that determines the radiative pressure is \citep{Mishchenko2002,Hofner2008}: 
\begin{equation}
\kappa_\mathrm{rp}(\lambda) = \kappa_\mathrm{abs}(\lambda) + (1-g_\mathrm{sca}) \kappa_\mathrm{sca}(\lambda),
\end{equation}
where $\kappa_\mathrm{abs}$ and $\kappa_\mathrm{sca}$ are the absorption and scattering opacities, respectively, and $g_\mathrm{sca}$ is the average cosine of the scattering angle. 

The ratio of the radiative pressure force to the gravitational attraction is \citep{Hofner2018}:
\begin{equation}
\Gamma = \frac{\widehat{\kappa}_\mathrm{rp}L_\star \psi}{4\pi cGM_\star}.
\end{equation}
$\widehat{\kappa}_\mathrm{rp}$ is the flux--averaged radiative pressure opacity (cross section per unit mass):
\begin{equation}
\widehat{\kappa}_\mathrm{rp}(\lambda) = \int \kappa_\mathrm{rp}(\lambda) F_\star(\lambda)d\lambda\Bigl/\int F_\star(\lambda)d\lambda.
\end{equation}
$F_\star(\lambda)$ is the SED of an M2I supergiant \citep{Pickles1998}. $\widehat{\kappa}_\mathrm{rp}$ is provided in the fourth column of Table~\ref{tab:radpressure}.

\begin{deluxetable}{cccccc}[t!]
\caption{Parameters of dust species relevant for radiative pressure analysis.
\label{tab:radpressure}}
\tablewidth{0pt}
\tablehead{\colhead{dust species} & \colhead{$A_\mathrm{sol}$} & \colhead{$\log_{10}\epsilon_\mathrm{c}$} & \colhead{$\widehat{\kappa}_\mathrm{rp}$, cm$^2/$g} &  \colhead{$\psi^{-1}$}  & \colhead{$\Gamma$} \\ \colhead{(1)} & \colhead{(2)} & \colhead{(3)} & \colhead{(4)} & \colhead{(5)} & \colhead{(6)}}
\startdata
{\tt inn-cor} & 51 & 6.52 & 1087 & 8318 & 0.26 \\
{\tt side-sil} & 123.4 & 7.5 & 3393 & 284 & 24 \\
{\tt outer-sil} & 123.4 & 7.5 & 6172 & 284 & 43 \\
\enddata
\tablecomments{Dust species: {\tt inn-cor} --- corundum of the inner envelope, sec.~\ref{subs:innerenv_mcrt}. {\tt side-sil} --- silicate of the side cloud, sec.~\ref{subs:sidecloud_mcrt}. {\tt outer-sil} --- silicate of the outer shell, sec.~\ref{subs:outershell_mcrt}.}
\end{deluxetable}

The dust--to--gas mass ratio $\psi$ is \citep{Gail2020}:
\begin{equation}
\psi = \frac{A_\mathrm{sol}\epsilon_\mathrm{c}}{1+4\epsilon_\mathrm{He}},
\end{equation}
where $A_\mathrm{sol}$ is the atomic weight of the dust material per atom of the key element in dust (Al is for corundum, Si is for silicates), $\epsilon_\mathrm{c}$ and $\epsilon_\mathrm{He}$ are the elemental abundances of the key element of the dust material and helium, respectively. The values of $\psi$ expected for solar--like abundances \citep{Lodders2009} and computed assuming full conversion of the available element into dust are provided in the third column of Table~\ref{tab:radpressure}. The helium abundance is $\epsilon_\mathrm{He}=10.99$ \citep{Nieva2012}. Note that $\psi$ for silicate dust is close to $1/200$ --- the number which was adopted for RSGs atmospheres by \citet{MauronJosselin2011}.

Using $\psi$ and $\widehat{\kappa}_\mathrm{rp}$, and knowing the fundamental parameters of the star $L_\star=3.7\times10^5L_\odot$, $M_\star=15M_\odot$, it is possible to compute $\Gamma$. Table~\ref{tab:radpressure} contains results for corundum of the inner envelope, silicates of the side cloud, and silicates of the outer shell. Light pressure on corundum dust in the inner envelope does not provide enough force to overcome the gravitational pull acting on the gas--dust mixture. On the other hand, conditions in the side cloud and the outer shell favor a dust--driven wind.

Strictly speaking, from the inner edge of the inner envelope the angular radius of the photosphere is $37^{\circ}$, thus radiation pressure will be reduced by factor of 0.9. For the outer edge, the angular radius is $14^{\circ}$ and reduction factor is 0.98. This is only a minor reduction in $\Gamma$, which, for the inner envelope, is already significantly smaller than unity. For the side cloud one can reliably consider the star as a point--like source. We neglect this effect, as it does not change the qualitative picture described above.

\section{DISCUSSION}
\label{sec:discussion}

\subsection{Wind driving}


We determined the mass of the corundum in the inner envelope to be \Mdustinner, which corresponds to a gas mass of \Mgasinner assuming full conversion of Al into corundum. Taking into account a mass loss rate of $3.7\cdot10^{-6}M_\odot$yr$^{-1}$ at the inner edge of outer shell, this translates into a typical time spent by the gas in the corundum region of $30$~yr. The velocity needed to cover the distance between the inner and outer edges of the inner envelope in this time is $3.0$~km$\cdot$s$^{-1}$. We note that this is an average velocity; in reality, the local velocity is likely to be much higher due to turbulence \citep{Ohnaka2017,Kee2021}.

By comparing this to the results of \citet{Gail2020,Kee2021}, one can conclude that the inner dust envelope is below the point where the wind becomes supersonic. Although this region clearly contains dust, the latter cannot accelerate the gas–dust mixture, due to $\Gamma<1$ (see Table~\ref{tab:radpressure}). Recently, \citep{Schirmer2025} analyzed conditions for dust--driven wind in the vicinity of AGB star R~Dor on the basis of high--angular resolution observations with SPHERE. They found $0.1~\mu$m dust particles which under realistic assumptions have $\Gamma<1$, therefore cannot drive the wind.

We note that $\Gamma$ is not negligible; hence, the radiation pressure experienced by dust should be taken into account when considering the wind dynamics in models, even close to the photosphere. The uncertainty in the Al condensation efficiency introduces some ambiguity into this discussion. Lower efficiency would lead to a higher gas mass and a longer crossing time for the gas through the corundum dust region. Besides, there are indications, from our data for \muCep (Fig.~\ref{fig:multiepoch}) and for other RSGs \citep{Kervella2011,Kervella2016b,Cannon2021}, that inner region of circumstellar environment is highly inhomogeneous, therefore significant variations of $\Gamma$ are expected. Simultaneous observations of AlO gas emission in submillimeter waves would help to lift these degeneracies \citep{Kaminski2016}. 

A stable scattering envelope has been found around Betelgeuse at distances of $1-2R_\star$ from the photosphere \citep{Haubois2023}. Perhaps this feature can be found around all RSGs, given the appropriate resolution and sensitivity. Similar envelopes in the atmospheres of O-rich AGB stars have been studied in more detail \citep{Norris2012,Ohnaka2016}. 

Higher in the atmosphere, we found a dusty outflow in the form of a fan (side cloud) extending to distances of $22R_\star$, assuming $R_\star=8.95$~AU. 
Irregular structures, so--called clumps, at larger distances from the star ($194-9750R_\star$, recalculated for the distance and stellar radius adopted here) were reported earlier by \citet{Cox2012,Montarges2019}. In the detailed maps obtained in the 1.3 mm CO emission line with NOEMA by \citet{Montarges2019}, the clump closest to the star (C1 in their notation) is located at $176 R_\star$ from the star at P.A.=$203^{\circ}$. This P.A. is remarkably close to the direction of the side cloud from the present work (P.A.$=200^{\circ}$), and it is tempting to assume that these two features are manifestations of the same outflow. 

However, \citet{Montarges2019}, using kinematic analysis, showed that the angle between the direction to the C1 clump from the star's center and the line of sight is $40^{\circ}$. Meanwhile, the side cloud from the present work lies approximately in the sky plane. Therefore, there is an angle of $\approx60^{\circ}$ between them when viewed from the center of the star. Additionally, clump C1 has a dynamical age of $210$~yr, assuming a distance to the object of 870 pc, and there is a clear gap between it and the central object in the maps presented by \citet{Montarges2019}. Thus, we conclude that clump C1 and our side cloud are associated with two distinct mass ejection events.

The gas masses of the clumps reported by \citet{Montarges2019} cover the range $(2.2\div32.0)\times10^{-5}M_\odot$ (scaled to the distance of 870~pc adopted here). The mass of the side cloud detected in the present work is $1.3\times10^{-5}M_\odot$ (for a dust--to--gas mass ratio of 1/284), thus resembling the less massive clumps of \citet{Montarges2019}. 

The average gas mass loss rate through the side cloud, taking into account its age of 29~yr, is $4.5\times10^{-7}~M_\odot$yr$^{-1}$. This is approximately 8 times smaller than the total average mass loss rate of the star at the inner edge of the outer shell. Unresolved gas kinematics analysis by \citet{Montarges2019} also favors an isotropic gas wind. At the same time, about 80\% of the mass of the side cloud is contained within a solid angle of 0.22~sr. Therefore, although the side cloud contains only a fraction of the total mass loss rate, it is a factor of 7 denser than the average density in the rest of the outflow. 



We arrive at the conclusion that, in the case of \muCep, at distances \router from the photosphere, the dust outflow is much more concentrated than the gas outflow. This strongly suggests that the global outflow is driven by a process different from radiative pressure on dust, supporting similar conclusions for another RSG, $\alpha$~Sco, by \citet{Cannon2021}. 

It is entirely possible that in the direction of the side cloud, radiation pressure is more important than the mechanism lifting the gas in other directions. Indeed, the estimates made in Sec.~\ref{sec:radpressure} show $\Gamma\gg1$ inside the gas cloud.

The bottom panel of Fig.~\ref{fig:geometric_temporal_flux} shows the gradual bluing of the side cloud across the considered period of time. The simplest explanation for this is the decreasing optical depth of the side cloud as it departs from the star and expands. We tested this hypothesis with MCRT modeling assuming a constant wind velocity; the results are added to the bottom panel of Fig.~\ref{fig:geometric_temporal_flux}. It can be seen that indeed some minor decrease of colors can be expected, although the actual magnitude of the effect is not explained quantitatively. The variations of colors of the side cloud will be investigated in more detail in the future.

Incomplete condensation of Al would have minor consequences for the conclusions about the inner envelope. At the same time, for the side cloud interpretation, the fraction of available material converted to silicate dust is a major unknown. We highlight the need to observe the inner environment of \muCep with other observational methods, sensitive to gas emission. Longer baselines of 1.7~km, made available at NOEMA recently (e.g. \citep{Beuther2026}), would make it possible to marginally resolve the side cloud in the 1.3~mm CO~line. Such observations would constrain the kinematics of the side cloud and provide information about gas mass loss in other directions.

Analysis of thermal radiation from dust in the side cloud would be essential for confirming its chemical composition. Presently, adequate angular resolution in mid--IR could be achieved only with the NOMIC instrument at LBTI \citep{Hoffmann2014,Isbell2025}.

\subsection{Side cloud origin}

The reason why dust is formed in a specific direction may be that the gas is several times denser there. Another possible explanation is that both the gas density enhancement and dust generation are consequences of some other process taking place deeper in the atmosphere, in the photosphere, or even in the stellar interior.

The motion of gas at distances of $<R_\star$ from the photosphere of \muCep was studied by \citet{LopezAriste2023} by multi--epoch spatially unresolved spectropolarimetry covering the period 2015--2022, which overlaps significantly with the period that we study here: 2018--2026. According to \citet{LopezAriste2023} the star underwent two major plasma lifting events in 2018--2022, one having a characteristic P.A. of $\approx 100^{\circ}$ and another at P.A.$\approx0^{\circ}$. Apparently, those events are unrelated to the generation of the side cloud at \router, since they do not show a preferred direction coinciding with the P.A. of the side cloud and have a much shorter lifetime.

While the radial extension of clumps detected by \citet{Montarges2019} can be attributed to the dispersion of expansion velocity, the young age of the side cloud considered in the present work allows us to reliably estimate the timescale of its generation --- 30~yr, which hints at a possible mechanism involved. The latter cannot be related to inhomogeneities induced by convection, as the expected timescale in this case is several months \citep{Chiavassa2011}. Neither can it be the pulsation, as the corresponding period is expected to be $<1000^d$ \citep{Cox1980}. However, in models by \citet{Ma2025} longer timescales associated with pulsation {\it modulation} were observed.

One possible scenario is the influence of a stellar companion. The hypothesis of binarity has been invoked to explain the variability of Betelgeuse (see e.g. \citep{Goldberg2024}). In case of Betelgeuse a companion was indeed suspected based on speckle interferometric observations by \citet{Howell2025} and later detected by \citet{Montarges2026}. One could say that the time interval of 200~yr between the C1 clump \citep{Montarges2019} and the generation of the side cloud in the present work is the orbital period of a putative stellar companion. 
However, it would be difficult to explain the stability of the position angle of the side cloud in this case. Moreover, the irregular appearance of the clump distribution \citep{Montarges2019} raises serious doubts about the applicability of this hypothesis here. DSP could have missed other clouds at larger distances from the star, where they scatter less light and the contrast with the star is too large.

\muCep exhibits quasi--periodic changes in its visible flux at timescales of decades \citep{Larsen2021}. This phenomenon, known as the long secondary period, is typical of evolved stars, including RSGs \citep{Yang2011}. According to \citet{Larsen2021}, since 1985 the star has shown two periods: $\approx8$~yr and $\approx15$~yr, timescales very similar to that of the side cloud generation discussed in the present work. It deserves mention that for a distant observer situated on the axis of the side cloud, the star would appear to have undergone a decades--long fade in brightness with an amplitude of $\approx1.5-2^m$ in the $V$ band (Table~\ref{tab:mcrt_approx}). 

Such fadings were observed indeed over the past 200~yr for extreme RSG VY~CMa \citep{Humphreys2021} and recently, on a shorter timescale, for RW Cep \citep{Anugu2023} and Betelgeuse \citep{Taniguchi2022}. \citet{Humphreys2021} correlated fadings with clumps in the circumstellar environment of VY~CMa. \citet{OGorman2015} proposed a magnetic cool spot as the explanation for a collimated clump generation over 30--50~yr. 

The 30~yr cloud generation in a specific direction is difficult to reconcile with possible rotation of the star. For the similar RSG Betelgeuse, a rotation period of $36\pm8$~yr was estimated by \citet{Kervella2018}. Even such slow rotation would significantly smear the cloud unless the side cloud is located directly above the pole of the star. Another possible orientation of rotation axis is in the sky plane at P.A. of $\approx110^{\circ}$ and the southern side of the star moves away from the observer, shifting the dust--generating region to the far side of the star. In this case we may underestimate the mass loss through the side cloud.









\section{CONCLUSION}
\label{sec:conclusion}

Resolved optical observations of the close environment of the RSG \muCep obtained with Differential Speckle Polarimetry reveal a dusty reflection nebula dominated by two components: an inner envelope surrounding the star at distances \rinner and a cloud localized at \router. Using the MCRT code RADMC3D \citep{Dullemond2012}, we construct a unified model describing our observations of dust--scattered radiation at 550, 625, and 880~nm and thermal radiation in the form of an integral SED from 450~nm to 160~$\mu$m. The model consists of a star and a three-component dusty environment. In addition to the two components discovered in scattered light, the third one is an extended outer shell, which dominates the SED at wavelengths longer than 9~$\mu$m. 

The gas masses of the inner envelope, side cloud and outer shell are \Mgasinner, \Mgasside, \Mgasshell, respectively. In the inner envelope, the radiative pressure experienced by dust is incapable of driving the wind. The situation is different in the side cloud, where the Eddington factor $\Gamma$ is much larger than unity and a dust-driven wind is likely to develop. However, the average mass loss through the side cloud in gas is $4.5\times10^{-7}~M_\odot\,\mathrm{yr}^{-1}$, which is $\approx8$ times smaller than the average mass loss rate of the star at the inner edge of the outer shell. Thus, the major part of the mass loss is not associated with the side cloud. Significantly larger particles were found in the outer shell, at distances $>22R_\star$, than in the side cloud, thus indicating continuing dust growth at these distances.

The \nepochs epochs of resolved observations spanning a period of $\tintrv$~yr clearly indicate the outward motion of the side cloud at a velocity of \Vskycloud. At the same time, the expansion of the inner envelope is negligible. This again supports the outcome of the radiative pressure analysis that in the region of the inner envelope the wind has not yet developed its high velocity and is not dust--driven. On the other hand, in the side cloud the wind is clearly accelerated to terminal velocity. The age of the side cloud is 31~yr, and judging by its radial extent, the timescale of its generation is similar. This long timescale excludes a possible connection of the side cloud with an isolated convection cell or a pulsation episode. 

\section*{Data availability}

The DSP observations and the results of the geometric fit are available at \zenodo.

\section*{Acknowledgments} 

We are grateful to the engineering and scientific staff of the Caucasian Mountain Observatory of SAI MSU. We thank Dr. Alexey Berezhnoy for discussions regarding chemical composition of dust particles. The comments by anonymous referee helped us strengthen the analysis and improve the presentation. The work of B.S.S. and I.A.S. was conducted under the state assignment of Lomonosov Moscow State University. The work of M.S.M. was conducted under the state assignment of Institute of astronomy of Russian academy of Sciences.

AI tools (Deepseek) were used to improve the visualizations in this manuscript. No text in this manuscript was generated by LLMs. Responsibility for the final manuscript lies entirely with the authors.

This publication makes use of data products from the Wide-field Infrared Survey Explorer, which is a joint project of the University of California, Los Angeles, and the Jet Propulsion Laboratory/California Institute of Technology, funded by the National Aeronautics and Space Administration.

The version of the ISO data presented in this paper correspond to the Highly Processed Data Product (HPDP) set called ``A uniform database of SWS 2.4-45.4 micron spectra'' by G.C. Sloan et al., available for public use in the ISO Data Archive

This publication makes use of data products from the Two Micron All Sky Survey, which is a joint project of the University of Massachusetts and the Infrared Processing and Analysis Center/California Institute of Technology, funded by the National Aeronautics and Space Administration and the National Science Foundation.

This research has also made use of the NASA/ IPAC Infrared Science Archive, which is operated by the Jet Propulsion Laboratory, California Institute of Technology, under contract with the National Aeronautics and Space Administration.

This work has made use of data from the European Space Agency (ESA) mission {\it Gaia} (\url{https://www.cosmos.esa.int/gaia}), processed by the {\it Gaia} Data Processing and Analysis Consortium (DPAC, \url{https://www.cosmos.esa.int/web/gaia/dpac/consortium}). Funding for the DPAC has been provided by national institutions, in particular the institutions
participating in the {\it Gaia} Multilateral Agreement.

We acknowledge with thanks the variable star observations from the AAVSO International Database contributed by observers worldwide and used in this research.

\appendix

\section{Observational log}
\label{app:obslog}

All observational epochs of DSP are presented in Table~\ref{tab:obslog}.

\footnotesize
\setlength{\tabcolsep}{4pt}
\startlongtable
\begin{deluxetable*}{cccccccccccccc}
\tablecaption{Observation log for DSP.}
\tablehead{
\colhead{UT Date} & \colhead{Detector} & \colhead{$T_{\rm acc}$} & \colhead{$T_{\rm exp}$} & \colhead{Seeing} & \multicolumn{3}{c}{550 nm} & \multicolumn{3}{c}{625 nm} & \multicolumn{3}{c}{880 nm}\\
\colhead{} & \colhead{} & \colhead{} & \colhead{} & \colhead{} & \colhead{$G_{\rm EM}$} & \colhead{$I_{\rm tot}$} & \colhead{$\sigma_{\rm R}$} & \colhead{$G_{\rm EM}$} & \colhead{$I_{\rm tot}$} & \colhead{$\sigma_{\rm R}$} & \colhead{$G_{\rm EM}$} & \colhead{$I_{\rm tot}$} & \colhead{$\sigma_{\rm R}$}\\
\colhead{} & \colhead{} & \colhead{(s)} & \colhead{(ms)} & \colhead{(arcsec)} & \colhead{} & \colhead{($10^7$ ph/s)} & \colhead{($10^{-3}$)} & \colhead{} & \colhead{($10^7$ ph/s)} & \colhead{($10^{-3}$)} & \colhead{} & \colhead{($10^7$ ph/s)} & \colhead{($10^{-3}$)}\\
\colhead{(1)} & \colhead{(2)} & \colhead{(3)} & \colhead{(4)} & \colhead{(5)} & \colhead{(6)} & \colhead{(7)} & \colhead{(8)} & \colhead{(9)} & \colhead{(10)} & \colhead{(11)} & \colhead{(12)} & \colhead{(13)} & \colhead{(14)}
}
\startdata
2017-12-02 & EMCCD & 301.8 & 29.7 & 0.97 & 50 & 8.17 & 1.05 & 10 & 14.1 & 2.38 & 1 & 26.7 & 0.54 \\
2017-12-03 & EMCCD & 295.5 & 29.7 & 0.97 & 169 & 1.97 & 8.16 & 34 & 3.46 & 3.57 & 25 & 5.91 & 1.37 \\
2017-12-10 & EMCCD & 354.8 & 29.7 & 1.50 & 131 & 6.02 & 6.48 & 55 & 10.9 & 3.11 & 16 & 20.1 & 1.57 \\
2018-02-27 & EMCCD & 236.1 & 29.7 & 1.56 & 380 & 2.78 & 11.49 & 98 & 4.47 & 5.91 & 57 & 6.65 & 2.51 \\
2018-04-02 & EMCCD & 176.7 & 29.7 & 1.31 & 107 & 6.04 & 10.44 & 70 & 10.5 & 4.93 & 12 & 18.7 & 2.31 \\
2018-04-25 & EMCCD & 221.1 & 29.7 & 2.28 & 475 & 3.64 & 4.77 & 183 & 6.95 & 8.22 & 82 & 13.8 & 3.38 \\
2018-05-27 & EMCCD & 208.1 & 29.7 & 1.18 & 88 & 4.14 & 9.06 & 43 & 8.73 & 3.74 & 15 & 17.2 & 11.59 \\
2018-07-23 & EMCCD & 206.5 & 29.7 & 1.51 & 75 & 7.32 & 9.98 & 56 & 13.3 & 4.84 & 20 & 20.1 & 2.06 \\
2018-07-30 & EMCCD & 206.3 & 29.7 & 1.04 & 93 & 6.07 & 7.07 & 21 & 11.3 & 3.19 & 10 & 16.9 & 1.54 \\
2018-08-25 & EMCCD & 206.3 & 29.7 & 1.08 & 43 & 6.70 & 6.40 & 21 & 12.3 & 3.39 & 13 & 18.4 & 1.60 \\
2018-09-30 & EMCCD & 206.3 & 29.7 & 1.31 & 76 & 7.11 & 7.18 & 43 & 12.6 & 3.83 & 24 & 17.8 & 1.76 \\
2018-11-18 & EMCCD & 206.2 & 29.7 & 2.88 & 500 & 1.95 & 24.36 & 355 & 5.06 & 9.78 & 72 & 7.89 & 3.68 \\
2019-01-20 & EMCCD & 208.1 & 29.7 & 1.58 & 60 & 6.42 & 7.70 & 20 & 12.0 & 4.37 & 22 & 21.5 & 0.99 \\
2019-10-26 & EMCCD & 206.2 & 29.7 & 1.05 & 43 & 7.08 & 6.23 & 23 & 12.2 & 3.44 & 6 & 20.8 & 1.45 \\
2019-12-20 & EMCCD & 206.2 & 29.7 & 2.00 & 148 & 7.65 & 1.39 & 37 & 12.1 & 6.34 & 27 & 20.1 & 0.65 \\
2020-04-05 & EMCCD & 206.1 & 29.7 & 1.35 & 500 & 1.04 & 3.93 & 500 & 1.61 & 13.99 & 41 & 12.3 & 0.53 \\
2020-04-07 & EMCCD & 206.2 & 29.7 & 1.36 & 106 & 8.66 & 1.22 & 75 & 15.3 & 5.41 & 7 & 23.5 & 0.43 \\
2020-06-07 & EMCCD & 206.1 & 29.7 & 1.20 & 43 & 10.1 & 1.10 & 22 & 17.4 & 4.20 & 14 & 25.2 & 0.46 \\
2020-08-17 & EMCCD & 206.6 & 29.7 & 1.23 & 103 & 8.31 & 1.03 & 43 & 15.6 & 4.91 & 15 & 23.3 & 0.49 \\
2020-12-25 & EMCCD & 216.5 & 29.7 & 0.68 & 53 & 4.53 & 0.74 & 11 & 9.15 & 2.67 & 7 & 16.5 & 0.29 \\
2021-04-29 & EMCCD & 206.2 & 29.7 & 1.08 & 68 & 7.99 & 1.08 & 24 & 13.5 & 4.00 & 17 & 23.5 & 0.49 \\
2021-05-28 & EMCCD & 206.1 & 29.7 & 1.45 & 97 & 6.85 & 1.45 & 49 & 12.6 & 4.93 & 17 & 18.3 & 1.04 \\
2021-07-17 & EMCCD & 206.0 & 29.7 & 0.71 & 18 & 7.99 & 0.51 & 8 & 14.0 & 2.22 & 1 & 22.7 & 0.21 \\
2021-09-09 & EMCCD & 206.3 & 29.7 & 1.14 & 114 & 8.29 & 1.14 & 45 & 14.4 & 5.43 & 14 & 23.2 & 0.46 \\
2021-10-21 & EMCCD & 210.2 & 29.7 & 0.69 & 15 & 10.6 & 1.05 & 6 & 18.5 & 2.99 & 6 & 32.8 & 0.82 \\
2021-12-24 & EMCCD & 205.5 & 29.7 & 1.48 & 79 & 6.62 & 1.36 & 61 & 10.8 & 6.06 & 20 & 21.7 & 0.62 \\
2021-12-31 & EMCCD & 205.6 & 29.7 & 1.00 & 59 & 0.96 & 1.44 & 186 & 3.02 & 9.70 & 19 & 25.0 & 0.93 \\
2022-01-08 & EMCCD & 205.6 & 29.7 & 0.93 & 47 & 4.42 & 1.07 & 48 & 8.13 & 1.04 & 19 & 12.9 & 0.39 \\
2022-03-22 & EMCCD & 205.5 & 29.7 & 0.96 & 28 & 9.24 & 1.18 & 12 & 16.5 & 5.24 & 7 & 27.0 & 0.32 \\
2022-05-31 & EMCCD & 205.5 & 29.7 & 1.24 & 46 & 9.33 & 1.16 & 15 & 15.8 & 4.49 & 18 & 23.8 & 0.70 \\
2022-12-09 & CMOS & 206.6 & 5.00 & 0.99 & 1 & 4.97 & 2.06 & 1 & 8.12 & 1.48 & 1 & 25.1 & 0.53 \\
2023-04-04 & CMOS & 217.2 & 5.00 & 1.31 & 1 & 3.83 & 3.58 & 1 & 7.04 & 2.88 & 1 & 22.8 & 1.11 \\
2023-08-02 & CMOS & 209.8 & 5.00 & 1.01 & 1 & 5.81 & 2.81 & 1 & 9.69 & 2.23 & 1 & 24.1 & 0.80 \\
2023-08-26 & CMOS & 209.8 & 5.00 & 1.27 & 1 & 3.40 & 3.94 & 1 & 4.76 & 2.90 & 1 & 19.6 & 0.97 \\
2023-09-30 & CMOS & 209.8 & 5.00 & 0.89 & 1 & 6.21 & 1.72 & 1 & 10.5 & 1.23 & 1 & 26.2 & 0.48 \\
2024-01-11 & CMOS & 217.2 & 5.00 & 1.31 & 1 & 6.56 & 2.94 & 1 & 10.8 & 2.25 & 1 & 27.5 & 0.87 \\
2024-03-01 & CMOS & 217.2 & 5.00 & 1.03 & 1 & 4.67 & 2.49 & 1 & 7.63 & 1.87 & 1 & 19.1 & 0.71 \\
2024-10-27 & CMOS & 209.8 & 5.00 & 0.98 & 1 & 5.69 & 1.19 & 1 & 9.01 & 1.27 & 1 & 29.1 & 0.88 \\
2025-05-23 & CMOS & 217.2 & 5.00 & 1.44 & 1 & 4.71 & 2.47 & 1 & 7.57 & 1.60 & 1 & 25.8 & 1.06 \\
2025-11-03 & CMOS & 217.2 & 5.00 & 0.86 & 1 & 6.23 & 0.47 & 1 & 10.2 & 0.37 & 1 & 25.5 & 0.41 \\
2026-01-07 & CMOS & 150.2 & 5.00 & 1.34 & 1 & 6.97 & 0.88 & 1 & 11.0 & 0.66 & 1 & 27.2 & 0.60 \\
2026-07-04 & CMOS & 150.2 & 5.00 & 1.28 & 1 & 3.97 & 2.74 & 1 & 6.73 & 1.57 & 1 & 20.8 & 1.18 \\
2026-08-08 & CMOS & 150.2 & 5.00 & 0.95 & 1 & 5.02 & 1.85 & 1 & 8.59 & 1.09 & 1 & 25.2 & 0.69 \\
\enddata
\tablecomments{$G_\mathrm{EM}$ is electron multiplication factor, 1 for CMOS, seeing is given for band 625 data, $T_\mathrm{acc}$ ---  total accumulation time for each band, $T_\mathrm{exp}$ --- exposure time,  $\sigma_R$ --- error of $\mathcal{R}$ estimation at $0.5\,f_c$.}\label{tab:obslog}
\end{deluxetable*}
\normalsize

\section{Posteriors for models}
\label{app:corner}

\begin{figure*}[ht]
  \center
  \includegraphics[width=0.8\linewidth]{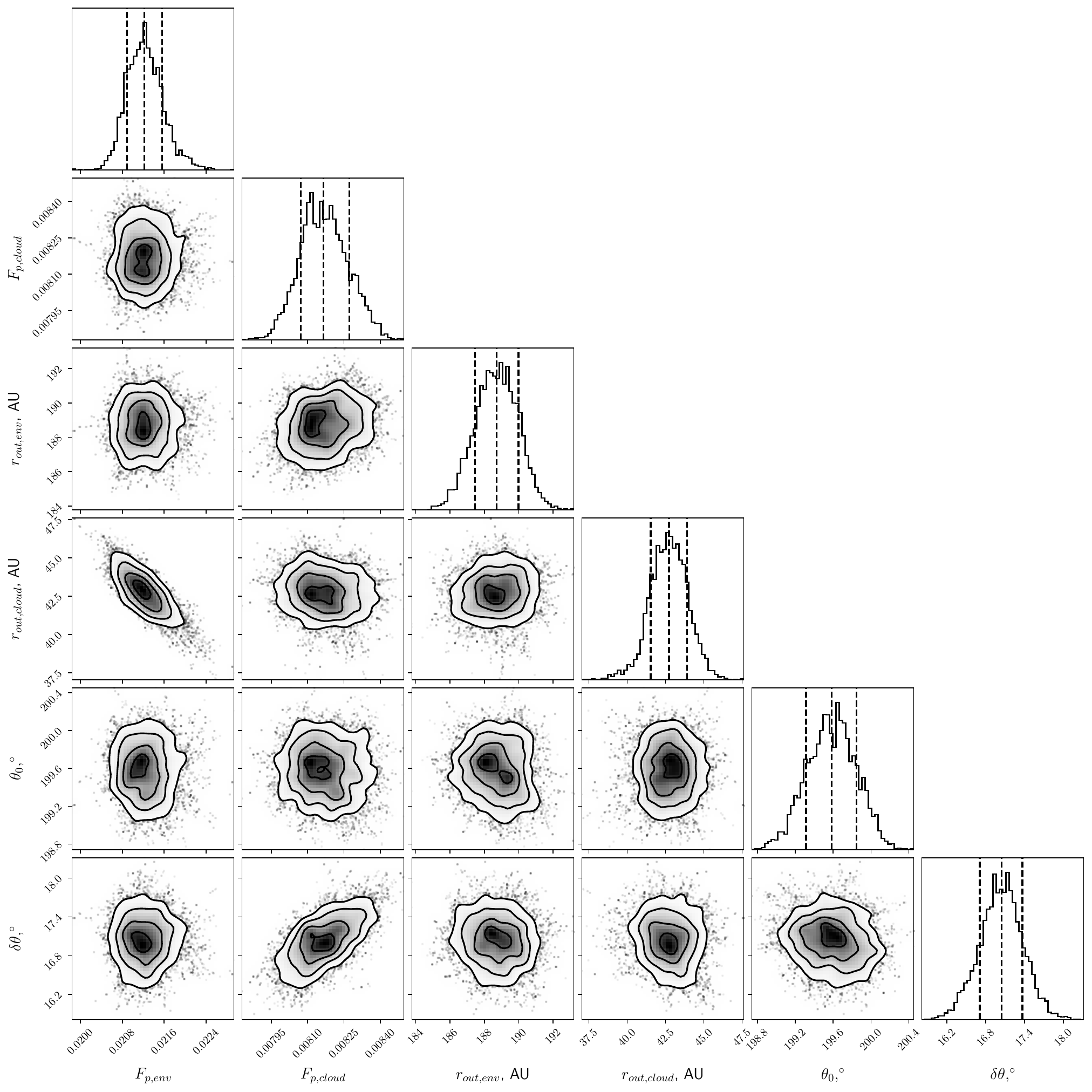}
  \caption{Corner plot of the posterior probability for parameters of the geometric modeling (Sec.~\ref{sec:geometric}). Parameters: $F_\mathrm{p,env}$ --- relative polarized flux of the inner envelope with respect to the total flux of the star, $F_\mathrm{p,cloud}$ --- same quantity for the side cloud, $r_\mathrm{out,env}$ --- radius of the outer edge of the inner envelope,  $r_\mathrm{out,cloud}$ --- same quantity for the side cloud, $\theta_0$ --- central P.A. of the side cloud, $\sigma_\theta$ --- characteristic angular width of the side cloud.}
  \label{fig:geom_corner}
\end{figure*}

\begin{figure*}[ht]
  \centering
  \gridline{\fig{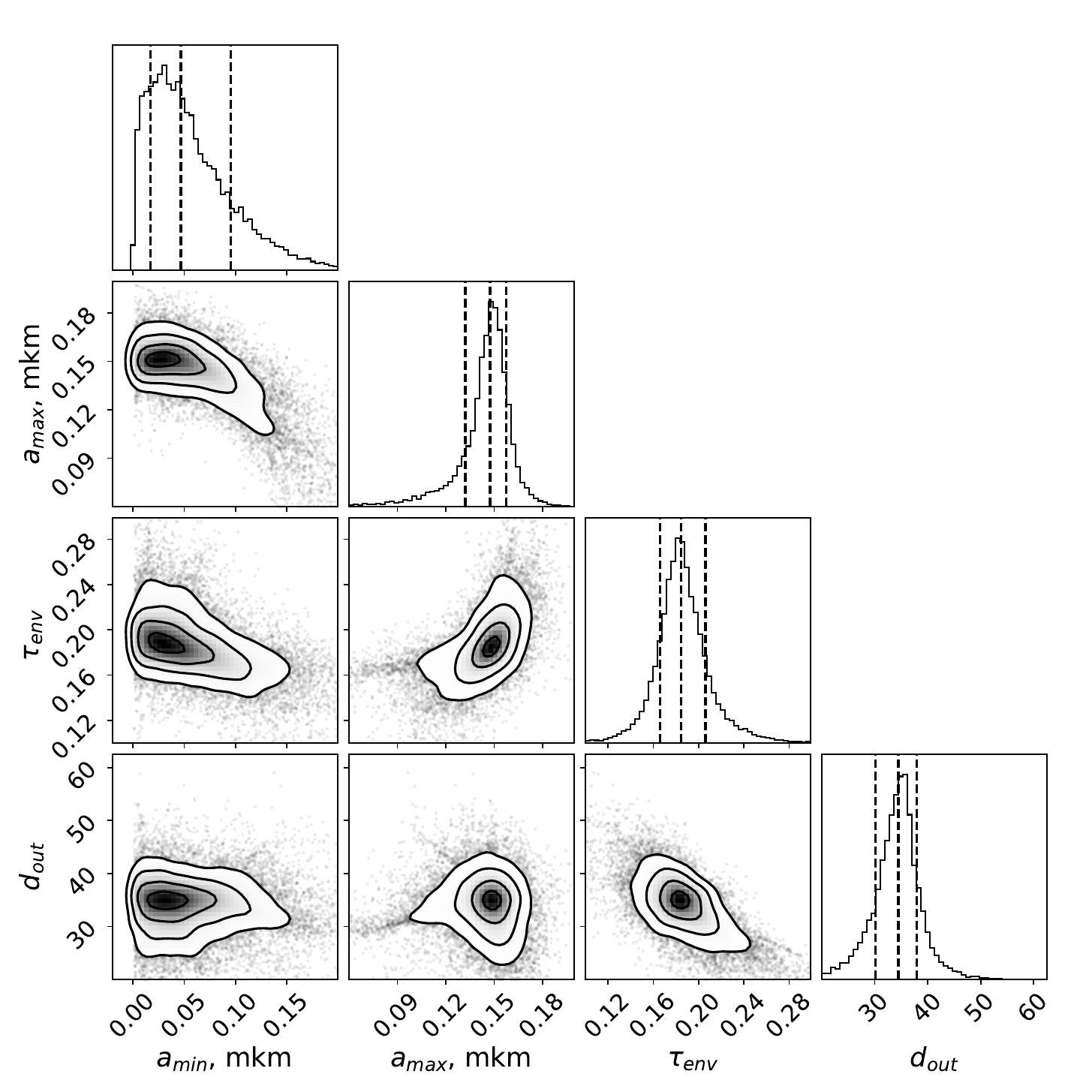}{0.48\textwidth}{(a)}
            \fig{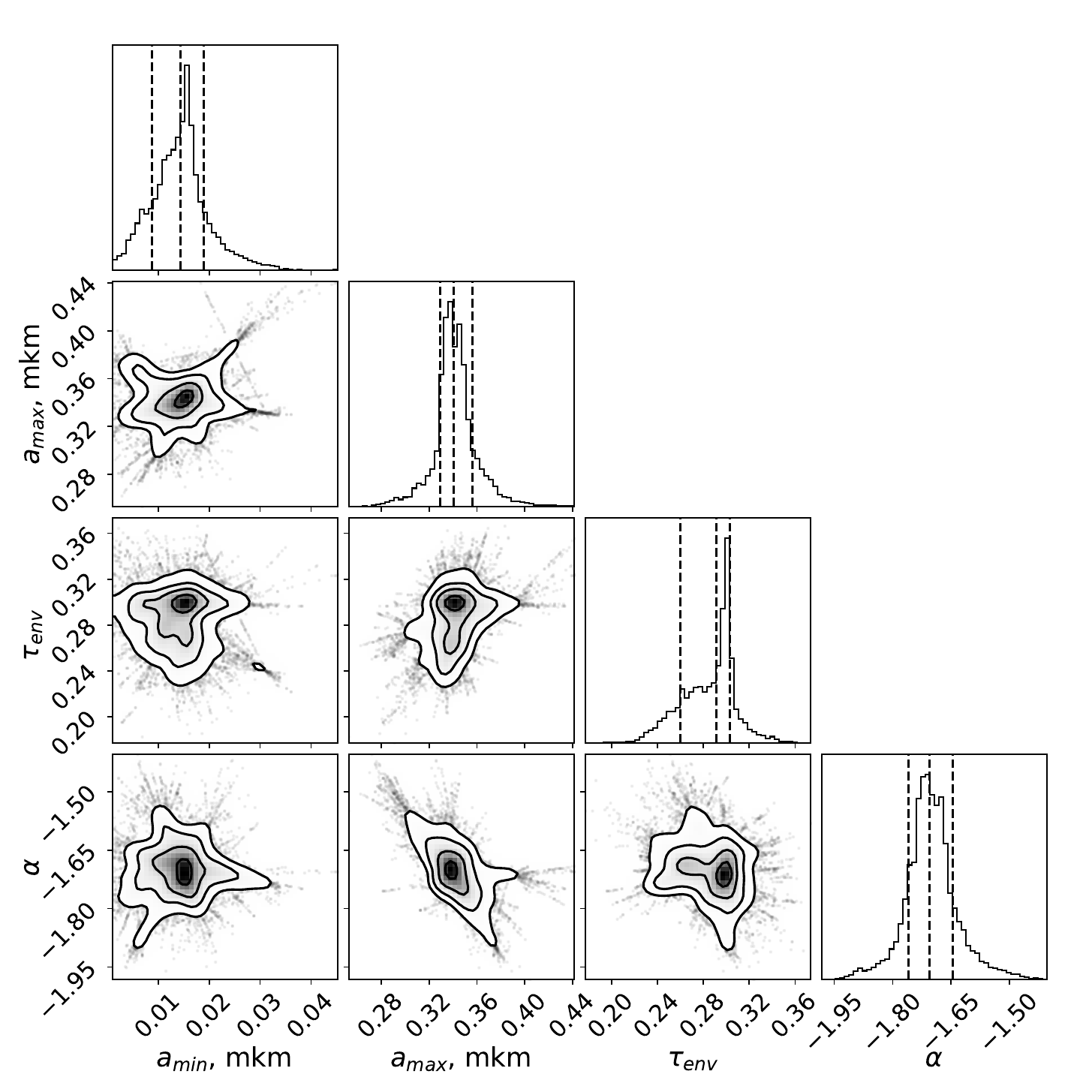}{0.48\textwidth}{(b)}}
  \caption{Corner plots of the posterior probability for parameters of the MCRT modeling. (a)~Inner envelope (Sec.~\ref{subs:innerenv_mcrt}). Parameters: $a_\mathrm{min}$ --- minimum radius of dust particle, $a_\mathrm{max}$ --- maximum radius of dust particle, $\tau_\mathrm{env}$ --- optical depth of the envelope at $\lambda=500$~nm, $d_\mathrm{out}$ --- radius of the outer edge of the inner envelope. (b)~Outer shell (Sec.~\ref{subs:outershell_mcrt}). Parameters: $a_\mathrm{min}$, $a_\mathrm{max}$, $\tau_\mathrm{env}$ --- same meaning as in panel (a), $a$ --- exponent of density dependence on radius.}
  \label{fig:env_mcrt_corner}
  \label{fig:shell_mcrt_corner}
\end{figure*}

\begin{figure*}[ht]
  \center
  \includegraphics[width=0.8\linewidth]{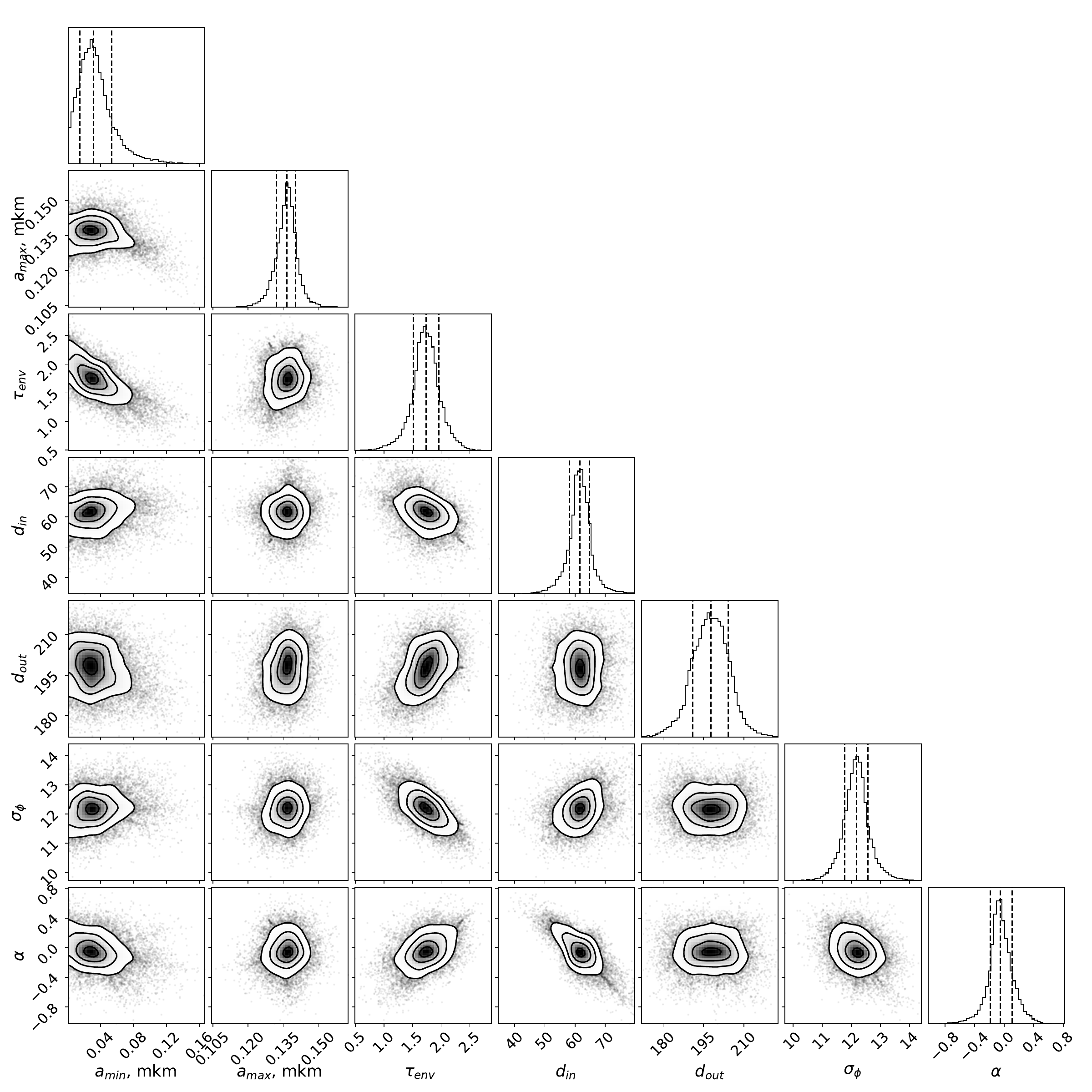}
  \caption{Corner plot of the posterior probability for parameters of the MCRT modeling of the side cloud (Sec.~\ref{subs:sidecloud_mcrt}). Parameters: $a_\mathrm{min}$ --- minimum radius of dust particle, $a_\mathrm{max}$ --- maximum radius of dust particle, $\tau_\mathrm{env}$ --- optical depth of the envelope at $\lambda=500$~nm, $d_\mathrm{in}$, $d_\mathrm{out}$ --- inner and outer edge of the side cloud, $\sigma_\phi$ --- angular extent of the cloud, $a$ --- exponent of density dependence on radius.}
  \label{fig:side_mcrt_corner}
\end{figure*}

This section presents the posterior distributions of parameters for the models. Fig.~\ref{fig:geom_corner} contains the results for the geometric modeling (Sec.~\ref{sec:geometric}). Figs.~\ref{fig:env_mcrt_corner}a,~\ref{fig:side_mcrt_corner},~and~\ref{fig:env_mcrt_corner}b display the posterior distribution for the parameters of the MCRT model of the inner envelope, side cloud, and outer shell, respectively.

%

\vspace{5mm}
\facilities{SAI:2.5m, IRAS, ISO, AAVSO}


\software{astropy \citep{2013A&A...558A..33A,2018AJ....156..123A,Astropy2022}}

\bibliography{sample631}{}
\bibliographystyle{aasjournal}



\end{document}